\documentclass[pdflatex,sn-nature]{sn-jnl}

\usepackage{graphicx}%
\usepackage{multirow}%
\usepackage{amsmath,amssymb,amsfonts}%
\usepackage{amsthm}%
\usepackage{mathrsfs}%
\usepackage[title]{appendix}%
\usepackage{xcolor}%
\usepackage{textcomp}%
\usepackage{manyfoot}%
\usepackage{booktabs}%
\usepackage{algorithm}%
\usepackage{algorithmicx}%
\usepackage{algpseudocode}%
\usepackage{listings}%
\usepackage{aas_macros}
\usepackage{pdfpages}

\theoremstyle{thmstyleone}%
\theoremstyle{thmstyletwo}%

\theoremstyle{thmstylethree}%

\begin{document}

\title[Magnetic star-planet interaction in the young exoplanet system DS~Tucanae~Ab]{Magnetic star-planet interaction in the young exoplanet system DS~Tucanae~Ab}

\author*[1,2]{\fnm{Leonardo A.} \sur{Dos Santos}}\email{ldsantos@stsci.edu}
\author[3]{\fnm{Andr\'es} \sur{Presa}}
\author[4]{\fnm{James E.} \sur{Owen}}
\author[5]{\fnm{Girish M.} \sur{Duvvuri}}
\author[6]{\fnm{R. O. Parke} \sur{Loyd}}
\author[3]{\fnm{Aline A.} \sur{Vidotto}}
\author[3,7]{\fnm{Stefano} \sur{Bellotti}}
\author[8]{\fnm{Vincent} \sur{Bourrier}}
\author[9,10]{\fnm{George W.} \sur{King}}
\author[11,12]{\fnm{Vladimir} \sur{Airapetian}}
\author[8]{\fnm{David} \sur{Ehrenreich}}
\author[13]{\fnm{Kevin} \sur{France}}
\author[8]{\fnm{Monika} \sur{Lendl}}
\author[1]{\fnm{Joshua D.} \sur{Lothringer}}
\author[14]{\fnm{Louise D.} \sur{Nielsen}}

\affil*[1]{\orgname{Space Telescope Science Institute}, \orgaddress{\city{Baltimore}, \state{MD}, \country{USA}}}
\affil[2]{\orgname{William H. Miller III Department of Physics and Astronomy, Johns Hopkins University}, \orgaddress{\city{Baltimore}, \state{MD}, \country{USA}}}
\affil[3]{\orgname{Leiden Observatory, Leiden University}, \orgaddress{\city{Leiden}, \country{The Netherlands}}}
\affil[4]{\orgname{Department of Physics, Imperial College London}, \orgaddress{\city{London}, \country{United Kingdom}}}
\affil[5]{\orgname{Department of Physics and Astronomy, Vanderbilt University}, \orgaddress{\city{Nashville}, \state{TN}, \country{USA}}}
\affil[6]{\orgname{Eureka Scientific}, \orgaddress{\city{Oakland}, \state{CA}, \country{USA}}}
\affil[7]{\orgname{Institut de Recherche en Astrophysique et Plan\'etologie, Universit\'e de Toulouse, CNRS, IRAP/UMR 5277}, \orgaddress{\city{Toulouse}, \country{France}}}
\affil[8]{\orgname{Observatoire astronomique de l'Universit\'e de Gen\`eve}, \orgaddress{\city{Versoix}, \country{Switzerland}}}
\affil[9]{\orgname{Department of Astronomy, University of Michigan}, \orgaddress{\city{Ann Arbor}, \state{MI}, \country{USA}}}
\affil[10]{\orgname{University of Warwick}, \orgaddress{\city{Warwick}, \country{UK}}}
\affil[11]{\orgname{American University}, \orgaddress{\city{Washington}, \state{DC}, \country{USA}}}
\affil[12]{\orgname{NASA Goddard Space Flight Center}, \orgaddress{\city{Greenbelt}, \state{MD}, \country{USA}}}
\affil[13]{\orgname{Laboratory for Atmospheric and Space Physics, University of Colorado Boulder}, \orgaddress{\city{Boulder}, \state{CO}, \country{USA}}}
\affil[14]{\orgname{University Observatory Munich, Ludwig-Maximilians-Universit\"at M\"unchen}, \orgaddress{\city{Munich}, \country{Germany}}}


\abstract{

Atmospheric escape is thought to be an important ingredient in the evolution of exoplanets, particularly during the early life of close-in sub-Neptunes, the most abundant population of known worlds. However, determining all the physical processes driving atmospheric mass-loss is limited by the lack of observational constraints. Here we observe the 45~Myr-old, transiting Neptune-sized exoplanet DS~Tucanae~Ab with the \emph{Hubble Space Telescope} and report significant absorption in the stellar Lyman-$\alpha$ line about four hours before mid-transit and again immediately after transit egress, with Doppler velocities between +100 and +400 km\,s$^{-1}$ in the stellar rest frame. This is indicative of a large cloud of neutral hydrogen infalling into the host star at high velocities, likely originating from atmospheric escape from DS~Tucanae~Ab. We find that this signal cannot be explained by stellar wind and radiation pressure only, and we suggest that the extended planetary exosphere is being shaped by interactions with the magnetized wind of the host star, extracting a stellar surface magnetic field in the order of 64 Gauss. Our study demonstrates that the sub-Neptunes exhibit intense atmospheric escape in their early lives, and that magnetic star-planet interactions may explain redshifted escape signatures observed in other transiting exoplanets.
}

\maketitle

\section{Introduction}
Photoevaporation models predict that super-Earth to Neptune-sized ($1.5~{\rm R}_\oplus < {\rm R} < 8.5~{\rm R}_\oplus$) planets lose a significant amount of their atmospheres during their early ages ($\tau < 100$ Myr), which is when the high-energy irradiation from their host star is the strongest \citep{Jackson12, Owen13}. It was not until \emph{K2} and \emph{TESS} discovered the first transiting planets around young stars \citep[][]{David16, Mann17, Ciardi18, Newton19} that we were able to test this hypothesis. By measuring the atmospheric escape rates from young planets, we can provide constraints for planetary evolution models in their early ages. The Neptune-size planet DS~Tucanae~Ab (hereafter DS~Tuc~Ab) is one of the nearest and youngest transiting exoplanets discovered to date \citep{Newton19, Benatti19}, with a radius $R = 5.70$ R$_\oplus$ and a mass upper limit $M < 14.4$ M$_\oplus$ \citep{Benatti21}. Located at only 44.1~pc from the Solar System \citep{Gaia22}, DS~Tuc~A is a bright (V = 8.55) and young ($\tau = 45$~Myr) G6V-type star and a member of the Tucana-Horologium association. Owing to its youth and the fact that the planet has a short orbital period (8.14~d), DS~Tuc~A~b is an outstanding target for studies of atmospheric escape around young planets using transit spectroscopy. 

In general, far-ultraviolet (FUV) transmission spectra of exoplanets trace upper atmospheres and are used to observe ongoing atmospheric escape. Observations in Lyman-$\alpha$, a spectral line at 1215.67~\AA\ that traces neutral hydrogen, tend to be less constraining for mass-loss rate estimates \citep{Owen2023} compared to other features, but they unlock valuable information about how an escaping atmosphere interacts with the wind and magnetic environment around a planet. These signals can be several to tens of percent deep owing to the sheer size of upper atmospheres, which can reach distances of many planet radii \citep[][]{Vidal03, Ehrenreich15}. Furthermore, due to their extension, upper atmospheres can assume a cometary shape, and develop a trailing tail whose signature persists as a long absorption after the planetary transit \citep{Lavie17, Bourrier18}. More recently, Lyman-$\alpha$ transmission spectra of mini-Neptunes have been used to infer the their formation conditions \citep{Loyd2025}, and showcase the potential of the technique to study small exoplanets. With respect to simulations, the combination of Lyman-$\alpha$ transit observations with reconstructed the stellar radial magnetic fields inferred from Zeeman-Doppler Imaging has been demonstrated an effective technique to study star-planet interactions, as shown for the exo-Neptune GJ~436b \citep{Bellotti2023, Vidotto2023}.

\begin{figure}[h]
    \centering
    \includegraphics[width=0.99\linewidth]{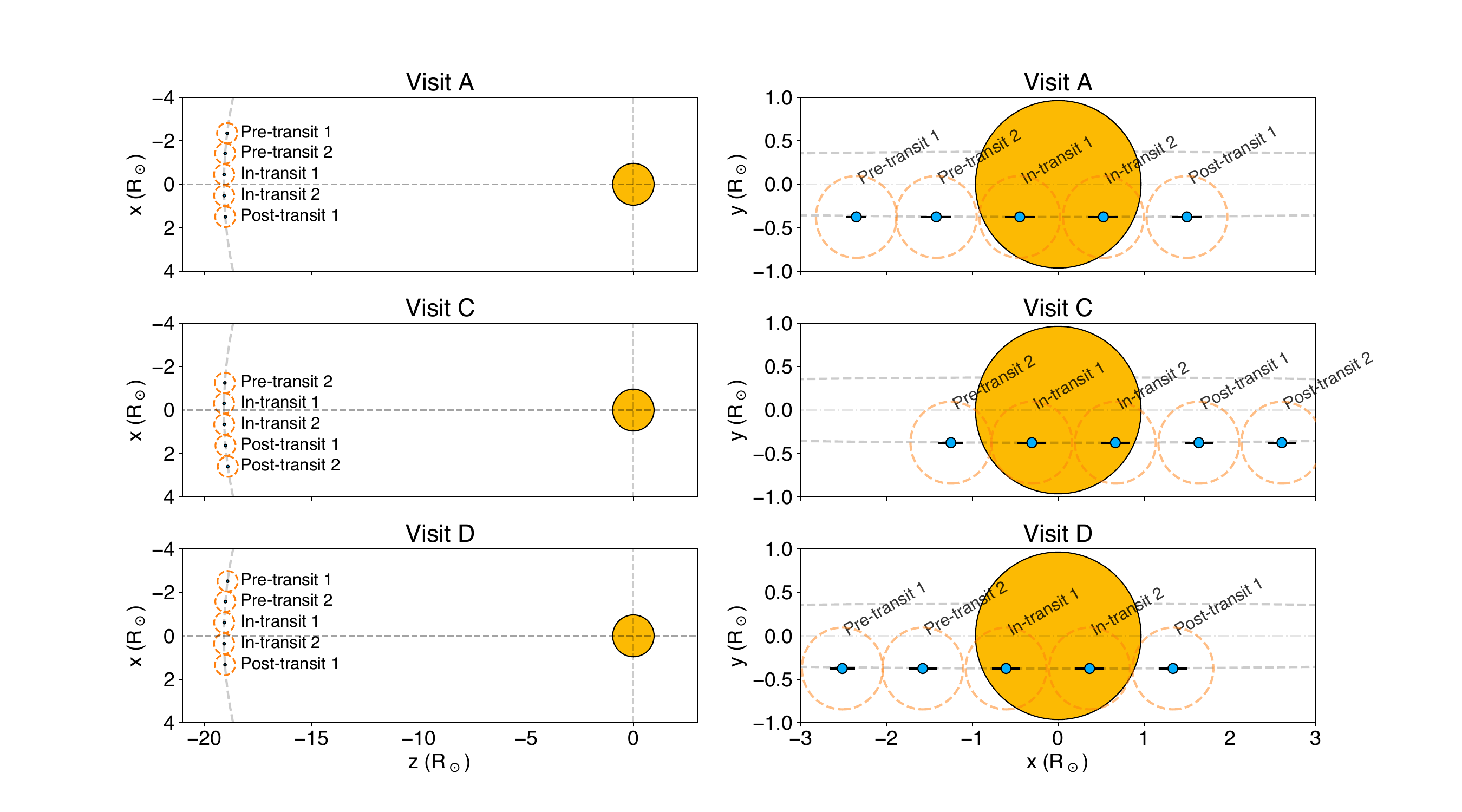}
    \caption{{\bf Transit observations geometry for Visits A, C and D}. The visits were observed on 2020 July 17, 2022 August 05 and 2022 August 13, respectively. Each visit has 5 exposures (labeled with the phases relative to the transit), the blue circles represent the position of the planet during the middle of an orbit, and the yellow circle represents the host star. All sizes are to scale and the origin is located at the center of the star. In all panels, the dashed circles represent the upper limit of the Hill radius of the planet. The left panels represent the top-down view of the orbit, with the observer to the left. The right panels represent the line of sight view; the horizontal error bars represent the path of the planet during each exposure.}
    \label{fig:fig1}
\end{figure}

We observed three transits of DS~Tuc~A~b using the \emph{Hubble Space Telescope} (\emph{HST}). Visit A was executed on 17 July 2020 (program GO-16085, PI: L. A. dos Santos). Visits C and D were performed on 13 August 2022 and 13 March 2023, respectively (program GO-16723, PI: L. A. dos Santos). Visit B, also from program GO-16723, was observed only partially on 05 August 2022 due a guide star failure during the first and second \emph{HST} orbits, and it does not cover the planet's transit (see the geometry of the observations in Figure \ref{fig:fig1} and the observations log in Extended Data Table 1). A large flare is detected in Visit B, which we discuss in the Methods \ref{sec:flare}. We describe the data reduction in Methods \ref{sec:data}. 

\section{Results}

\subsection{Lyman-$\alpha$ light curve analysis}
\label{sec:observations}

\begin{figure}[h]
    \centering
    \includegraphics[width=0.99\linewidth]{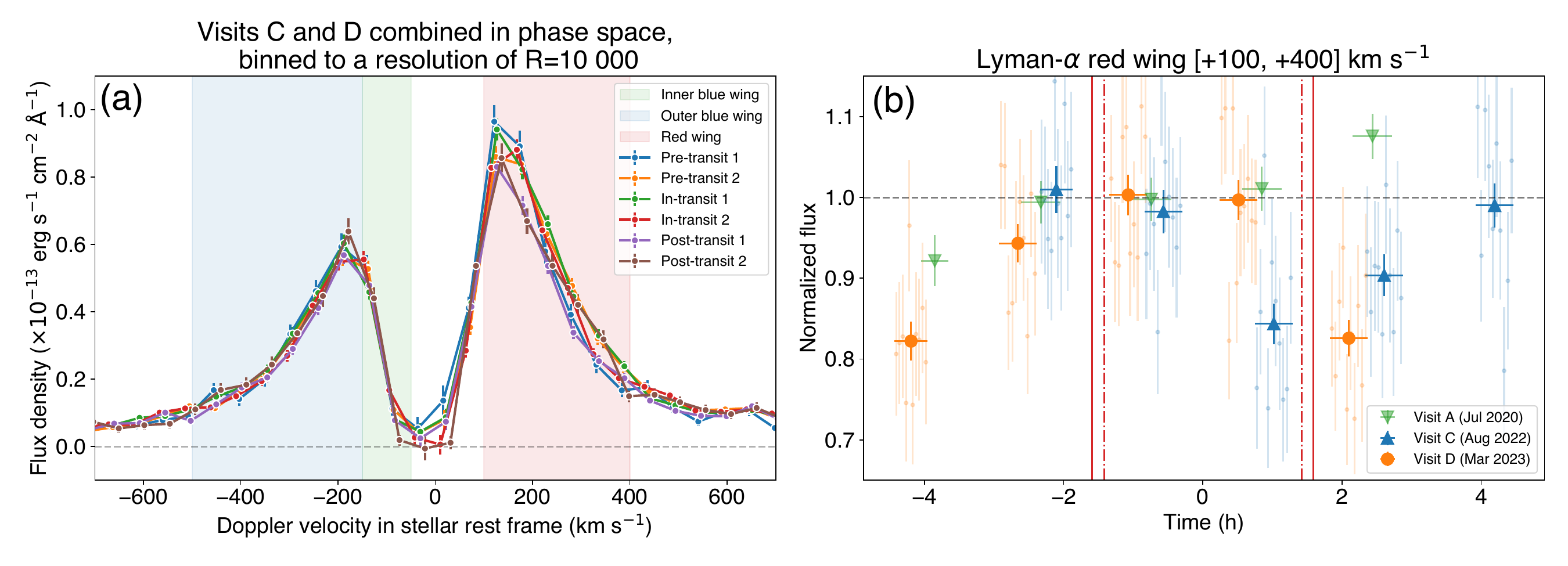}
    \caption{{\bf Lyman-$\alpha$ spectra and red wing transit light curve of DS~Tuc~Ab.} (a) Lyman-$\alpha$ spectra of DS~Tuc~A co-added in transit phase space and binned to the instrument's resolution element to facilitate visualization. The phases correspond to those defined in Figure 1. Data are presented as mean flux values $\pm$ standard deviation. (b) Lyman-$\alpha$ red wing transit light curve of DS~Tuc~A~b. The fluxes are normalized to an out-of-transit baseline defined in Section \ref{sec:lc-analysis}. Data are presented as mean flux values $\pm$ standard deviation. The vertical full lines represent the first and last transit contact times, while the dashed vertical lines correspond to the second and third transit contact times. The semi-transparent data points show the stellar fluxes at the subexposure level, while opaque points represent the stellar flux integrated over the full \emph{HST} orbit.}
    \label{fig:fig2}
\end{figure}

Atmospheric escape signals can be detected as an excess in-transit absorption in the Lyman-$\alpha$ blue wing at high Doppler velocities, since stellar wind, interactions with energetic neutral atoms and radiation pressure tend to produce highly blueshifted absorption during a transit \citep[][]{Holmstrom2008, Bourrier17, Carolan2021a} (see more details about the technique in Methods \ref{sec:lc-analysis}). Some planets also exhibit in-transit absorption in the red wing as well \citep[][]{Bourrier18, DSantos2019b, Loyd2025}, but the exact mechanism that explains the inflow of neutral H is not well understood yet \citep[][]{Matsakos2015, DYates2019, Colombo2024}. Following a visual inspection of the Lyman-$\alpha$ red wing profiles (see Figure \ref{fig:fig2}, panel a) and the results of the Doppler velocity integration range exploration in Methods \ref{sec:vel_sweep}, we calculate the light curves for the range [+100, +400]~km\,s$^{-1}$. The results of the flux-normalized time series are shown in the Figure \ref{fig:fig2}, panel b. The red wing light curves display a significant absorption during the egress of DS~Tuc~Ab in Visits C ($16\% \pm 3\%$) and D ($17\% \pm 2\%$), as well as a pre-transit absorption of $18\% \pm 2\%$ in Visit D occurring approximately four hours before the transit mid-center. The blue wing light curves have lower signal-to-noise ratio (see Extended Data Figure 1) and are discussed in Methods \ref{sec:blue_wing}. Visit A, which occurred in 2020, does not exhibit any red wing absorption as the planet transits. We postulate that the young host star and its surrounding environment change at timescales of a few years, possibly due to a short magnetic activity cycle, which changes the geometry of the planet's upper atmosphere and could explain the non-detection in Visit A \citep{Carolan2021a}. King et al. \citep{King2025} identified that the X-ray flux of DS~Tuc~A changes by a factor of 1.8 in only 8 months, which suggests the presence of an activity cycle and supports this hypothesis. We verified that the signal observed in Lyman-$\alpha$ is likely not due to stellar activity, since the metal line fluxes, a tracer of stellar activity, do not correlate with the Lyman-$\alpha$ fluxes (see Methods \ref{sec:metals}, Extended Data Figures 2 and 3). 

At this distance from the planet, the pre-transit signal is located far beyond its Hill radius, where the planet's gravity is not a dominant force. Three-dimensional hydrodynamic simulations of McCann et al. \citep{McCann2019} for a generic hot Jupiter yielded planetary signals with velocities as high as +150~km\,s$^{-1}$, but only for a weak stellar wind and with shallow absorption; this is the case because weak winds leave the planetary outflow unperturbed, and at high velocities we would be seeing the Lorentzian wings of the planetary absorption. If this is the case, such a signal would also be detected at high velocities in the blue wing, since it is symmetric. In addition, this scenario would produce a symmetric light curve, since the outflow is unperturbed by the stellar wind. In our observations, the outer blue wing shows a qualitatively similar light curve as the red wing (compare Figure \ref{fig:fig2}, panel b with Extended Data Figure 2), which could fit into the hypothesis of the symmetric Lorentzian wings of the planetary absorption. However, our Lyman-$\alpha$ light curves exhibit strong temporal asymmetries, indicating a highly perturbed outflow, which does not fit with the Lorentzian absorption hypothesis.

However, we propose that a more compelling hypothesis to explain this signal involves magnetic interaction. Three-dimensional magnetohydrodynamic simulations predict that the presence of planetary magnetic field can also generate a signature in the red wing. Carolan et al. \citep{Carolan2021b} simulated the escaping atmosphere of a generic magnetised hot Jupiter under super-Alfv\'enic interaction with the stellar wind, while Presa et al. \citep{Presa2024} extended this study to investigate sub-Alfv\'enic interactions. Regardless of the super-/sub-Alfv\'enic nature of the interaction, these works showed that the red wing absorption can arise naturally due to the presence of a dipolar planetary magnetic field. While in super-Alfv\'enic interactions the red wing signature was attributed to material occupying the volume of the planetary magnetosphere (closed-field lines) and inflowing back to the planet, in the sub-Alfv\'enic interactions, part of the red wing signature is created due to material traveling towards the star along magnetic field lines that connect star and planet. Notably, a combination of weaker stellar wind and stronger planetary fields led to more intense red wing absorption than in the blue wing \citep{Presa2024}; more specifically, the ratio of the absorption in our observation is approximately 1.5, which suggests an intermediate stellar wind strength between the wind and no-wind model predictions from Presa et al. \citep{Presa2024}. We discuss this possibility for the specific case of DS~Tuc~Ab below.

\subsection{A star-planet interaction hypothesis}\label{sec:hypothesis}

We would like to understand how the redshifted absorption could be formed before the transit and during egress. Due to the high magnetic activity of the star and the close-in distance of DS~Tuc~Ab, we hypothesize that a magnetic star-planet interaction could be taking place in the system. If, at the planet, the stellar magnetic fields are rotating slower than the planet is orbiting, any planetary material (which essentially has the same angular momentum as the planet when it is released) that becomes tied to a more slowly rotating magnetic field line is going to be braked, having angular momentum removed, and fall towards the star -- provided it can overcome the stellar wind ram pressure that accelerates it outwards. In addition, this material needs to remain neutral at large distances from the planet or, if it is ionized, recombine at a rate high enough to produce a detectable signal at those distances. Such a scenario of magnetically braked material leading the planet and falling towards the star would explain the red-shifted absorption. 

\begin{figure}[h]
    \centering
    \includegraphics[width=0.99\linewidth]{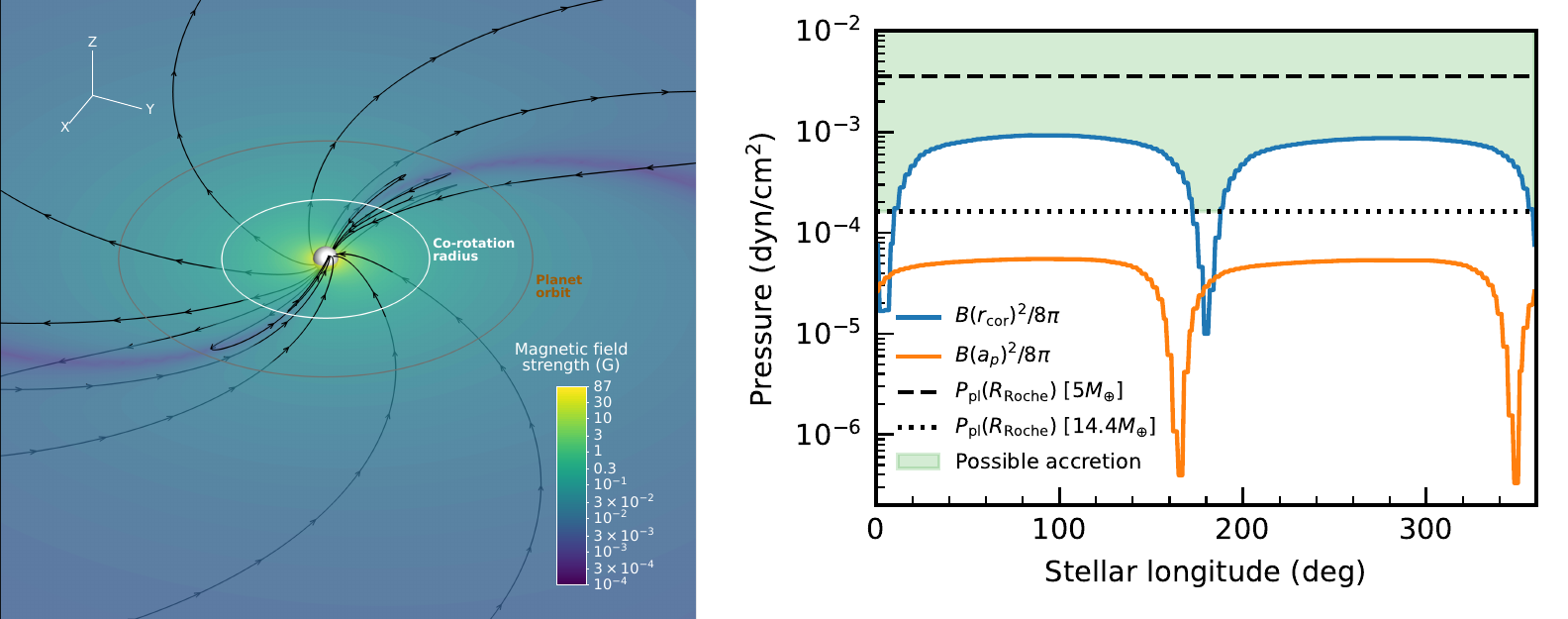}
    \caption{{\bf Magnetic and wind environment around DS~Tuc~Ab.} (a) Stellar wind model of DS~Tuc~A from Bellotti et al. \citep{Bellotti2026}. The color scale indicates the magnetic field strength. The star is shown as the central white sphere, and the black lines trace the stellar magnetic field. The white and brown circles mark the corotation radius and the planetary orbit, respectively. (b) Magnetic pressure along the orbital radius of DS~Tuc~Ab (orange), and along the corotation radius (blue). The black dashed and dotted lines show the pressure of the planetary outflow, computed from Equation~\eqref{eq:4}, for different planetary masses. The shaded green band indicates the regions where episodic accretion of planetary material might be possible.}
    \label{fig:fig3}
\end{figure}

\begin{figure}[h]
    \centering
    \includegraphics[width=0.75\linewidth]{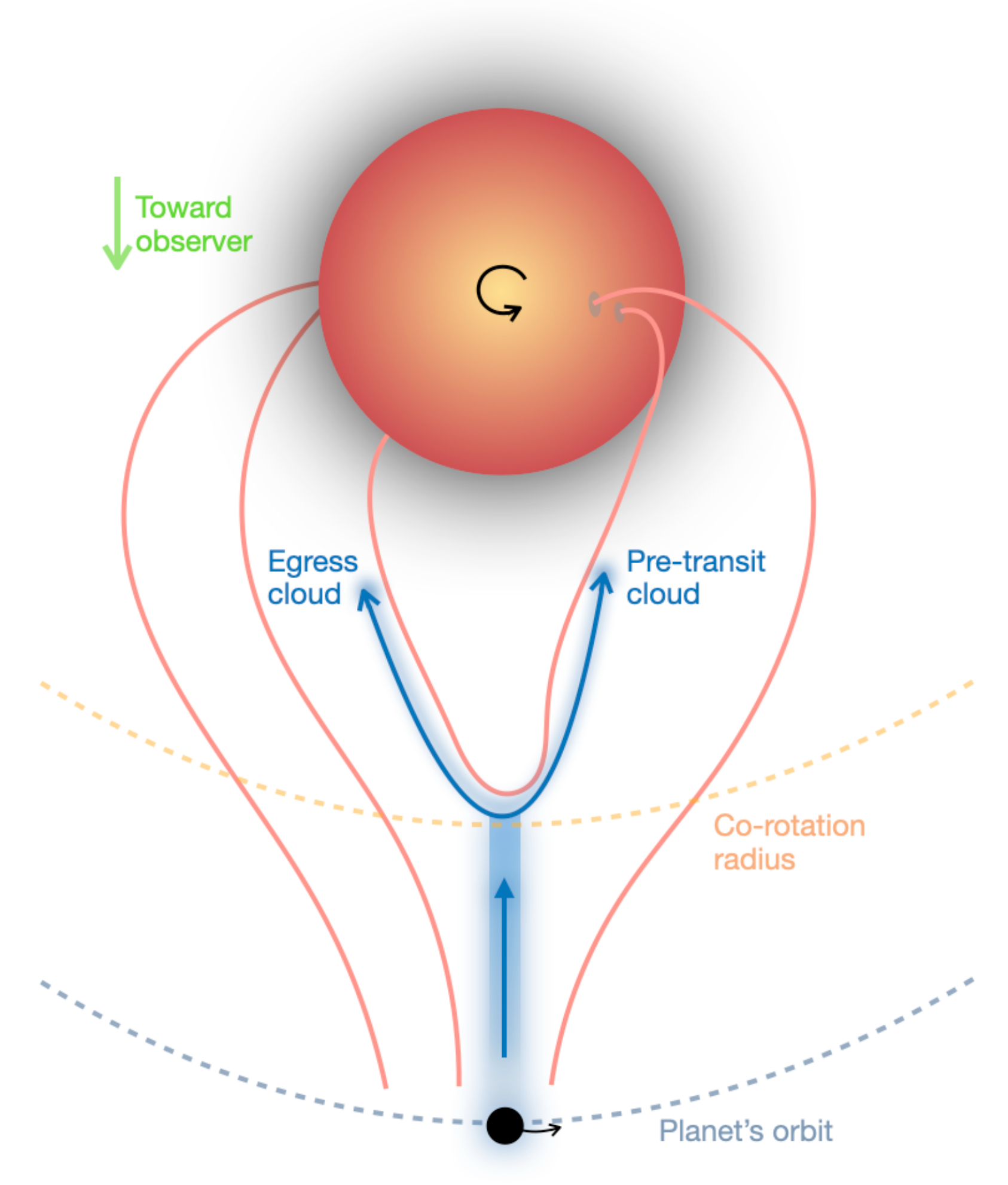}
    \caption{{\bf Toy model illustrating the proposed hypothesis to explain the pre-transit and egress Lyman-$\alpha$ signal.} The sizes of the star, the planet and distances are not to scale. In this model, provided that the outflow of the planet can overcome the stellar magnetic pressure, the escaping gas will accrete onto the host star and tie to the rotating magnetic field lines, producing absorption signatures that are asymmetric in relation to the transit center.}
    \label{fig:fig4}
\end{figure}

The host star DS~Tuc~A is rotating faster than the planet \citep[$P_{\rm rot} = 2.85$~d versus $P_{\rm orb} = 8.14$~d;][]{Zhou2020}, so the stellar magnetic field will be rotating faster than the planet given that these field lines are anchored on the star. Thus, to have a scenario where magnetically braked material can fall towards the star, we require any stellar field line to rotate slower than the planet. This could happen, for example, when there is magnetic reconnection that create stellar magnetic fields that are locally rotating slower than the planet in its vicinity. We are not aware of simulation work in this regime of a star rotating faster than a planet, as such work typically considers the opposite case \citep[][]{Matsakos2015}. As we show in Methods \ref{sec:parameter_space}, planetary material can be accreted towards the star when the planetary outflow is strong enough to push the interface of the stellar and planetary magnetospheres to a distance $r_{\rm m}$ from the star that is inside of the co-rotation radius $r_{\rm cor}$ . Based on the large-scale surface field strength inferred from Zeeman-Doppler imaging observations by Bellotti et al. \citep{Bellotti2026} ($B_{\star} = 64$~G), we find that $r_m$ can be higher than $r_{\rm cor}$ at some longitudes of the orbital plane, depending on the assumed planetary mass. But the field strength may be substantially weaker at some stellar longitudes, for instance near the current sheet (Figure \ref{fig:fig3}). In those regions, the magnetic pressure may drop below that of the planetary stream, such that $r_m < r_{\rm cor}$ and the material can be channeled toward the star along magnetic field lines, as illustrated schematically in Figure \ref{fig:fig4}. Furthermore, such a scenario would require a weak enough stellar wind such that it does not confine the planetary wind inside the planet's sonic point, which would reduce or even prevent the atmosphere from escaping \citep{Vidotto2020}. This condition is possible when the stellar wind mass-loss rate is less than $8 \times 10^{-11}$~M$_\odot$\,yr$^{-1}$ (see Methods \ref{sec:parameter_space}). This scenario of episodic magnetospheric accretion is consistent with the detections and a non-detection over different epochs of our observations. We discuss magnetic reconnection as a possible additional trigger for such episodes in the Methods \ref{sec:disc}.

\subsection{Mass-loss rate estimates}

\begin{figure}[h]
    \centering
    \includegraphics[width=0.99\linewidth]{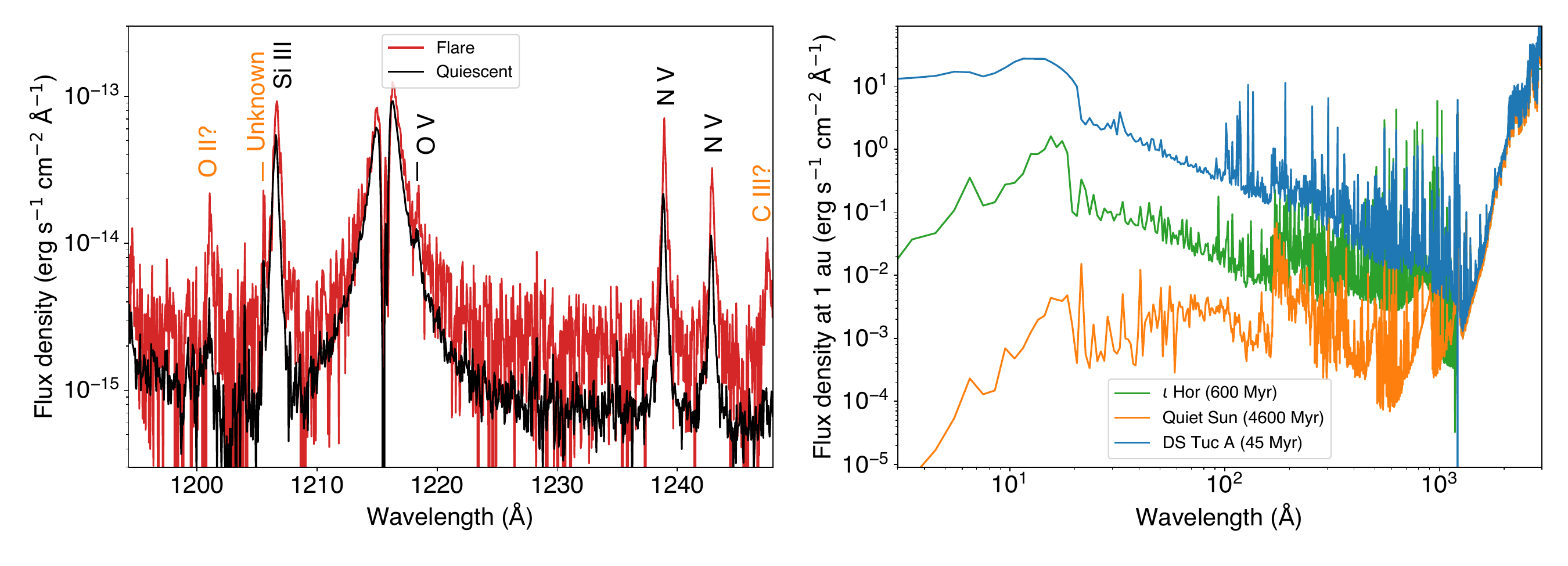}
    \caption{{\bf X-rays to ultraviolet spectrum of DS~Tuc~A.} (a) \emph{HST} STIS far-ultraviolet spectrum of DS~Tuc~A near the Lyman-$\alpha$ line in a combined exposure time of 10.66~h (black). The spectrum of the star in a flaring state (see the Methods \ref{sec:flare}) is shown in red with an exposure time of 1954~s, or 0.54~h. The spectral lines with a secure identification are marked with their species written in black; lines with uncertain identification are marked with orange characters. Data are presented as the mean flux values. (b) High-energy spectral energy distribution of the host star DS~Tuc~A (blue) based on a combination of observations from \emph{Chandra}, \emph{HST}/STIS and COS instruments. We also include the Sun's SED at an activity minimum (March-April 2008) and the SED of the young solar analogue $\iota$~Hor \citep{SForcada2019} for comparison.}
    \label{fig:fig5}
\end{figure}

A comparison between the X-rays to near-UV SED of DS~Tuc~A (see Methods \ref{sec:euv} and \ref{sec:reconstruction}) and the Sun at an activity minimum (Figure \ref{fig:fig5}) reveals that the exoplanet host star is three orders of magnitude brighter than its older counter part in the X-rays and extreme-UV (XUV), which likely plays a significant role in the atmospheric evolution of the young exo-Neptune orbiting the former. We also compare the SED of DS~Tuc~A with that of $\iota$ Hor, a $\sim$600~Myr solar analogue that was previously studied in Sanz-Forcada et al. \citep{SForcada2019}, which is brighter than the Sun in XUV wavelengths, but fainter than DS~Tuc~A. This result is consistent with the picture of a rotational and activity evolution according to the spin-down relation originally described in the seminal work of Skumanich \citep{Skumanich1972} and recent results on the EUV evolution of solar-type stars\citep{France2025}. 

We calculated one-dimensional atmospheric escape models for DS~Tuc~Ab using the ATES code \citep{Caldiroli2021} and used this SED model as input for the planetary irradiation. We do not include the effect of flares in our simulations. The ATES formulation assumes that the upper atmosphere of the planet consists only of H and He atoms, without heavier species. For this exercise, we assumed two compositions: a solar H/He ratio and a more He-poor ratio of 99/1, which is similar to that inferred for other exoplanets \citep{Lampon2021, Lampon2023}. The mass of the planet is unknown because of the challenges in measuring radial velocities of young host stars; in this model we conservatively assume that the planet's mass is 14.4~M$_\oplus$, which is the upper limit measured in the literature \citep{Benatti21}. For the solar composition, we obtain that the expected mass-loss rate of DS~Tuc~Ab is $9.3 \times 10^{11}$~g\,s$^{-1}$ or 4.9~M$_\oplus$\,Gyr$^{-1}$; for a He-poor composition, we estimate a similar mass-loss rate of $8.7 \times 10^{11}$~g\,s$^{-1}$ or 4.6~M$_\oplus$\,Gyr$^{-1}$. If we assume a typical exo-Neptune mass of 5~M$_\oplus$, the mass-loss rate increases by one order of magnitude. These results are consistent with a rapid evaporation and, barring any other process that decelerates mass loss, could lead to DS~Tuc~Ab losing a significant fraction of its atmosphere. We emphasize that this atmospheric escape model does not take into account process that can suppress mass loss, such as stellar wind confinement \citep{Vidotto2020, Wang2021, MacLeod2022} and metal enrichment \citep{Owen2012, Lopez2017, Owen2018}, so our estimated mass-loss rate is likely an upper limit. 

\section{Discussion}

Crucially, this simplified one-dimensional model estimates a neutral-H photoionization lifetime of 1500~s within a distance of 6~R$_{\rm p}$, which is larger than the value for an unshielded H atom near the orbit of the planet is (230~s). At farther distances from the planet, a pile up or extended structure of hydrogen with a large enough density can further self-shield interior parts of the extended atmosphere from photoionization \citep{Bourrier2015}, which can explain how the material stays neutral despite the strong XUV flux from the host star. To first order, we estimate that a partly-ionized layer of hydrogen with number density $\sim10^9$~cm$^{-3}$ located halfway from star to planet can self-shield layers closer to the planet's orbit and increase the photoionization lifetime by a factor of several. Such a H number density is consistent with those produced above the Hill radius of DS~Tuc~Ab in our one-dimensional ATES models, but they would dilute at farther distances from the planet. Thus, a pile up or an extended structure is required to provide the necessary self-shielding, similar to those produced in previous simulations \citep{McCann2019}. An accurate estimate of this effect requires detailed three-dimensional modeling, which is out of the scope of our work.

The large FUV flare detected in our observations (see Methods \ref{sec:flare}), the inferred XUV spectrum of the host star and the intense atmospheric escape rate estimated for DS~Tuc~Ab provide decisive observational evidence that young exoplanets undergo extreme mass loss in their early lives. We provide further evidence that the exosphere of the planet, fed by atmospheric escape, interacts with the magnetic environment around it, and that the latter is variable as well. We encourage the community to carry out future observational campaigns to better constrain the mass loss of DS~Tuc~Ab, such as transmission spectroscopy of metastable helium \citep{Allart2018, DSantos2023} and metallic species \citep{Vidal2004, Sing19, DSantos2019b} with long out-of-transit baselines to detect extended structures \citep{Allart2025}. This will inform more detailed theoretical simulations of the atmospheric escape around this benchmark young exo-Neptune, which we also strongly encourage, particularly with full three-dimensional, magneto-hydrodynamic formulations. Special attention should be given to mass-loss suppression mechanisms, such as stellar wind and magnetic field confinement, as well as metal enrichment. Finally, we also encourage the theoretical investigation of other physical processes that could explain the Lyman-$\alpha$ light curve signatures observed with HST, such as coronal mass ejections \citep{Namekata2026} and circumstellar debris structure unrelated to the planet.

\section{Methods}
\begingroup
\renewcommand{\tablename}{Extended Data Table}
\renewcommand{\figurename}{Extended Data Figure}
\setcounter{table}{0}
\setcounter{figure}{0}

\begin{table}
\caption[]{Observations log of DS~Tuc~Ab transits with \emph{HST}/STIS.}
\label{tab:obs_log}
\small
\begin{tabular}{ccccc}
\toprule
Visit & Dataset & Start time (BJD) & Exp. time (s) & Phase (h) \\
\midrule
\multirow{5}{*}{A} & \texttt{oe8ta1010} & 2020-07-17 19:16:29.900 & 1403.11 & $-3.99$ \\
& \texttt{oe8ta1020} & 2020-07-17 20:42:34.924 & 2044.18 & $-2.47$ \\
& \texttt{oe8ta1030} & 2020-07-17 22:17:50.924 & 2044.13 & $-0.88$ \\
& \texttt{oe8ta1040} & 2020-07-17 23:53:07.915 & 2044.20 & $+0.71$ \\
& \texttt{oe8ta1050} & 2020-07-18 01:28:23.915 & 2044.20 & $+2.30$ \\
\midrule
\multirow{5}{*}{B} & \texttt{oen502010}$^\dagger$ & 2022-08-05 22:16:06.312 & 0.0 & --- \\
& \texttt{oen502020}$^\dagger$ & 2022-08-05 23:46:18.312 & 0.0 & --- \\
& \texttt{oen502030} & 2022-08-06 01:21:31.304 & 1954.16 & $+8.87$ \\
& \texttt{oen502040}$^\ddagger$ & 2022-08-06 02:56:44.295 & 1954.18 & $+10.46$ \\
& \texttt{oen502050} & 2022-08-06 04:31:57.288 & 1954.19 & $+12.05$ \\
\midrule
\multirow{5}{*}{C} & \texttt{oen501010} & 2022-08-13 17:29:46.312 & 1703.17 & $-2.34$ \\
& \texttt{oen501020} & 2022-08-13 18:59:56.295 & 1954.12 & $-0.81$ \\
& \texttt{oen501030} & 2022-08-13 20:35:08.295 & 1954.18 & $+0.78$ \\
& \texttt{oen501040} & 2022-08-13 22:10:19.303 & 1954.20 & $+2.37$ \\
& \texttt{oen501050} & 2022-08-13 23:45:31.303 & 1954.19 & $+3.95$ \\
\midrule
\multirow{5}{*}{D} & \texttt{oen552010} & 2023-03-13 05:39:37.937 & 1703.05 & $-4.19$ \\
& \texttt{oen552020} & 2023-03-13 07:09:42.961 & 1954.18 & $-2.66$ \\
& \texttt{oen552030} & 2023-03-13 08:44:47.953 & 1954.17 & $-1.07$ \\
& \texttt{oen552040} & 2023-03-13 10:19:52.945 & 1954.18 & $+0.51$ \\
& \texttt{oen552050} & 2023-03-13 11:54:57.937 & 1954.17 & $+2.10$ \\
\bottomrule
\end{tabular}
\noindent{\footnotesize{Datasets marked with $^\dagger$ had a guide star failure and the STIS shutter did not open. The dataset marked with $^\ddagger$ was affected by a flare from the host star. Phases are in relation to the transit center.}}
\end{table}

\subsection{Data reduction and post-processing}\label{sec:data}

The transits of DS~Tuc~A~b were observed with the Space Telescope Imaging Spectrograph (STIS) using the FUV-MAMA detector and in time-tag mode. We setup the instrument to medium resolution (R$\sim$10,000) with the grating G140M centered on 1222 \AA\ and placed the spectrum in the D1 position of the detector to minimize contamination by the dark current. In addition, we set the slit width to its narrowest value of 0.05 arcsec in order to minimize geocoronal contamination as much as possible. The downside of utilizing a narrow slit is the introduction of slit losses, which causes time-dependent instrumental errors in flux measurements (also known as systematics, which we discuss below). The lower mass companion DS~Tuc~B was in the field of view of our observation (the separation between them is approximately 5 arcsec). It would have been fruitful to insert both stars in the slit to allow for a differential analysis of the spectral time series. However, due to orientation constraints of the telescope, we were not able to insert the companion star in the slit. Since DS~Tuc~A is one magnitude brighter than its nearby stellar companion, the telescope automatically acquired the correct target star.

The data were automatically reduced by the instrument's pipeline prior to the spectral extraction step, which we chose to perform manually. We visually identified the position of the spectral trace in the flat-fielded {\tt flt} files and extracted the spectra using the {\tt x1d} method of the {\tt stistools} package. We took advantage of the time-tag mode to break down each orbit into 10 subexposures in order to improve the time resolution of the observation. After the basic data reduction with the STIS pipeline, we corrected the time series data for two systematic effects: slit losses due to telescope breathing and wavelength calibration errors. We describe these corrections below.

\subsubsection{Correction for flux systematics}

Using the narrowest slit of STIS can potentially incur slit losses of flux during the exposures; in turn, these losses are reflected as systematic trends in the flux time series at high temporal resolution. There are two main sources of slit losses: i) changes in the position of the target star in the slit, both in the dispersion and cross-dispersion directions, and ii) changes in the point-spread function (PSF) seen by the detector due to thermal variations of the telescope -- also known as \textit{breathing}. We verified that the observed fluxes in the FUV passband (1200-1247~\AA) do not significantly correlate with the position of the observed target in relation to the dispersion direction of the slit (Pearson-r correlation coefficient of 0.06 in modulus). Thus, we conclude that the only systematics at play in this dataset is telescope breathing. We do not attempt to correct the dataset {\tt oen502040} (fourth orbit of Visit 2) for systematics because it is affected by a flare.

In order to correct for the breathing effect in the \emph{HST} observations, it is necessary to model them. We broke down each orbit to 10 subexposures, calculated the total FUV flux between 1200-1247~\AA\ for each subexposure, and subsequently phase-folded the flux time-series to the orbital period of the space telescope ($P_\mathrm{\it HST} = 95.42$~min). We fitted the phase-folded FUV fluxes to the following model:

\begin{equation}
   F_\mathrm{model} = F_\mathrm{nom}(k_\mathrm{orb}) \times f_\mathrm{sys} \mathrm{,}
  \end{equation}where $F_\mathrm{nom}$ is the nominal flux that would have been measured if no systematics were present, $k_\mathrm{orb}$ is the index of the orbit, and $f_\mathrm{sys}$ is the function that describes the systematics. We utilize a Fourier decomposition model for $f_\mathrm{sys}$ with a period equal to $P_\mathrm{\it HST}$, the same approach used by Bourrier et al. \citep{Bourrier17} and references therein:

\begin{equation}
 f(\phi_\mathrm{\it HST}) = 1 + \sum_{i=0}^{n} a_i \sin{\left( 2 i \pi \phi_\mathrm{\it HST} \right)} \mathrm{,}
\end{equation}where $n$ is the degree of the function, $a_i$ are the coefficients of the function, and $\phi_\mathrm{\it HST}$ is the phase of the exposure in relation to the orbit of the space telescope:

\begin{equation}
   \phi_\mathrm{\it HST} = \frac{t - t_\mathrm{ref}}{P_\mathrm{\it HST}} \mathrm{,}
\end{equation}where $t$ is the absolute time of the exposure and $t_\mathrm{ref}$ is the reference time. We simultaneously fit all orbits to models with the same $n$, and let $F_\mathrm{nom}(k_\mathrm{orb})$ and the $a_i$ coefficients be the free parameters. We used a Truncated Newton algorithm to maximize the log-likelihood of measuring the observed fluxes $F_\mathrm{obs}$ as follows:

\begin{equation}\label{eq:likelihood}
 \ln{p(F_\mathrm{obs}\ |\ \phi_\mathrm{\it HST}, {\bf p})} = -\frac{1}{2} \sum_m \left[ \frac{\left(F_\mathrm{obs,m} - F_\mathrm{model,m}\right)^2}{\sigma_\mathrm{m}^2} + \ln \left( 2 \pi \sigma_\mathrm{m}^2 \right) \right]\mathrm{,}
\end{equation}where ${\bf p}$ is the matrix containing the fitting parameters, $m$ is the index of the subexposure and $\sigma$ is the uncertainty of the measured flux. For Visits 1 and 3, we found that the maximum Bayesian Information Criterion (BIC) is obtained when fitting our data to models of degree $n = 1$. For Visit 2, we found that the BIC does not favor the presence of systematics. The resulting observed FUV fluxes and the best fit systematics models are shown in Supplementary Figure 1.

\subsubsection{Correction for wavelength zero-point offsets}

In addition to flux systematic effects, we also identified offsets between the emission line centers for each orbit observed in our time series. In order to measure these wavelength offsets, we fit Voigt profiles to the Si\,{\sc iii} line at 1206.5~\AA\ -- the strongest line in the STIS spectrum after Lyman-$\alpha$. The fits are performed by maximizing the log-likelihood similar to Equation \ref{eq:likelihood} and exploring the parameter space of line center and widths using the Markov-chain Monte Carlo code {\tt emcee} \citep{FMackey2019}. We measure Doppler velocity shifts varying from -20 to +20~km\,s$^{-1}$ (see Supplementary Figure 2), which is equivalent to 1-2~pixel. Although DS~Tuc is a binary system, the separation between stars A and B is more than 150~au and their orbital period is more than 1000~yr \citep{Newton19}, thus radial velocity variations induced by the binary stellar companion are not likely to be the cause for wavelength offsets. Thus, we conclude that the offsets are instrumental, but their exact sources are not known -- the absolute wavelength accuracy of STIS is, nominally, 0.2-0.5~pixel. We correct these offsets by shifting the wavelength solution of each exposure according to the measured Doppler velocity shifts.

\subsection{Transit light curve analysis}\label{sec:lc-analysis}

In this manuscript we focus on analyzing the transit light curves of the spectral emission lines present in the STIS spectrum of DS~Tuc~A. Due to interstellar medium (ISM) absorption, the core of the Lyman-$\alpha$ line (between approximate Doppler velocities -58 and +42~km\,s$^{-1}$ in the stellar rest frame) is not observable. Thus, we first analyze the Lyman-$\alpha$ profile time series and then break down the Lyman-$\alpha$ light curve analysis into the time series of the blue and red wing fluxes. This is the same approach adopted in several previous studies \citep[][]{Vidal03, Ehrenreich15, Lavie17}. 

A visual inspection of Lyman-$\alpha$ time-series spectra qualitatively suggests the presence of a broad absorption in the red wing in Visits C and D, as well as some variability in the inner and outer blue wing. Motivated by these features, we co-add the Lyman-$\alpha$ spectra in transit phase space, and visually identify regions on the Lyman-$\alpha$ line that show potential signals. The result of this co-addition is shown in Figure \ref{fig:fig2}, panel a, with which we confirm that the broad absorption is strongest at the phases Pre-transit 1, In-transit 2 and Post-transit 1. In order to determine more exact Doppler velocity ranges at which signatures are observed, we calculate in-transit absorption maps in a grid of flux integration ranges, whose details can be found in Methods \ref{sec:vel_sweep}.

Due to activity cycles, strong rotational modulation and active region growth and decay, the out-of-transit stellar fluxes have different baseline fluxes in different transits, particularly if the observations take place at different phases of the stellar rotational period (2.85~d \citep{Zhou2020}). Red-optical light curves from \emph{TESS} \citep{Newton19, Benatti19} give an indication of the variability amplitude of DS~Tuc~A, which is in the order of a few percent peak-to-peak. In order to take into account this visit-to-visit varying baseline, it is common practice to normalize the out-of-transit flux. The complexity for our analysis is that, since evaporating planets may display large pre- and post-transit absorption due to an extended exosphere \citep[][]{Zhang2023}, defining the out-of-transit baseline is non-trivial. Since the preliminary analysis described above suggests the presence of Lyman-$\alpha$ absorption in the phases Pre-transit 1, In-transit 2 and Post-transit 1, we decided to normalize the light curves by averaging the flux of the exposures in phases Pre-transit 2, In-transit 1 and Post-transit 2.

We start the analysis in the Lyman-$\alpha$ red wing since this is the wavelength range where we have identified a broad absorption in our time series observations. Planetary signals in the Lyman-$\alpha$ red wing are more seldom observed than in the blue wing; they are also particularly more difficult to interpret from a theoretical point of view (see the cases of, e.g., GJ~3470~b and GJ~436~b \citep{Bourrier18,DSantos2019b}). Following the results of the Doppler velocity integration range exploration in Methods \ref{sec:vel_sweep}, we calculate the light curves for the range [+100, +400]~km\,s$^{-1}$. The results of the normalized-flux time series are shown in Figure \ref{fig:fig2}, panel b.

\subsection{Defining the Lyman-$\alpha$ flux integration ranges}\label{sec:vel_sweep}

Given that exoplanets can have a wide variety of exospheric geometries that may or may not exhibit strong velocity fields, there is a combination of two uncertainties when interpreting Lyman-$\alpha$ transit light curves: (a) they may be asymmetric and not exactly follow the ingress and egress times of the optical transit, and (b) they may absorb Lyman-$\alpha$ photons at a wide range of Doppler velocities. We do not know these a priori. We deal with complication (a) first by inspecting Lyman-$\alpha$ profiles as a function of transit phase (see Figure \ref{fig:fig2}, panel a). This inspection suggests that the Lyman-$\alpha$ profile exhibit systematic absorption at specific transit phases; specifically for our observations, the pre-transit and egress phases exhibit strong absorption in the red wing.

After this initial inspection, we proceed to determine the Doppler velocity ranges in relation to the Lyman-$\alpha$ central wavelength at the stellar rest frame where this absorption occurs in a more quantitative manner. To this end, we calculate absorption maps in a grid of wavelength ranges that sweep velocities varying from -1000 to +1000~km\,s$^{-1}$. We present maps for each visit and each Lyman-$\alpha$ wing, and for two different flavors of transit windows: one that assumes the optical transit window (Supplementary Figure 3), and one that co-adds pre-transit + egress exposures (Supplementary Figure 4).

An inspection of the maps for the optical transit window (Supplementary Figure 3) shows that there is a significant ($\sim 3\sigma$) absorption in the blue wing between [-300, -50]~km\,s$^{-1}$ and a similar one if we integrate the red wing up to +400~km\,s$^{-1}$. However, the strongest, $> 5\sigma$ absorption signals are detected when we co-add pre-transit and egress exposures in Visits C and D (Supplementary Figure 4), more specifically between Doppler velocities [+100, +400]~km\,s$^{-1}$ in Visit C and [+100, +600]~km\,s$^{-1}$ in Visit D. These results motivated us to study the Lyman-$\alpha$ light curves with pre-transit and egress co-added and integrated between Doppler velocities [+100, +400]~km\,s$^{-1}$ in the stellar rest frame.

\subsection{Lyman-$\alpha$ blue wing light curves}\label{sec:blue_wing}

In previous studies, the atmospheric escape of neutral H has been detected between Doppler radial velocities $\sim$[-200, -50]~km\,s$^{-1}$ in the stellar rest frame \citep[][]{Vidal03, Lecavelier2010, Ehrenreich15, Bourrier18, BJaffel2022, Zhang2022}. We emphasize that this Doppler velocity range cited here is motivated mostly by the presence of enough of stellar photons at these wavelengths than the lack of exoplanetary neutral H with velocities outside of this range. In our exploration of the Doppler velocity integration range shown in Methods \ref{sec:vel_sweep}, we found a broad, moderately significant ($\sim 3\sigma$) absorption in the outer blue wing roughly between [-500, -150]~km\,s$^{-1}$; in addition, we found that the inner blue wing, between velocities [-150, -50]~km\,s$^{-1}$, is quiet. Thus, we compute the Lyman-$\alpha$ blue wing light curves in these two different bandpasses. For consistency, we normalize the blue wing light curves by assuming the same baseline as used for the red wing (see details in Methods \ref{sec:lc-analysis}). The normalized transit light curves are shown in Extended Data Figure 1. Our light curves suggest that the inner blue wing is quiet, displaying variations that are consistent with the expected noise level of the observations. The outer blue wing is quiet during Visit A, but displays a $12\% \pm 3\%$ absorption during the egress of DS~Tuc~Ab and $9\% \pm 3\%$ at $\sim$2.5 hours before the ingress during Visit D, similar to the red wing. The sub-Alfv\'enic models of Presa et al. \citep{Presa2024} do predict absorption in the blue wing as well, which is consistent with our observation.

\begin{figure}
    \centering
    \includegraphics[trim=30mm 360mm 30mm 360mm, width=0.99\linewidth]{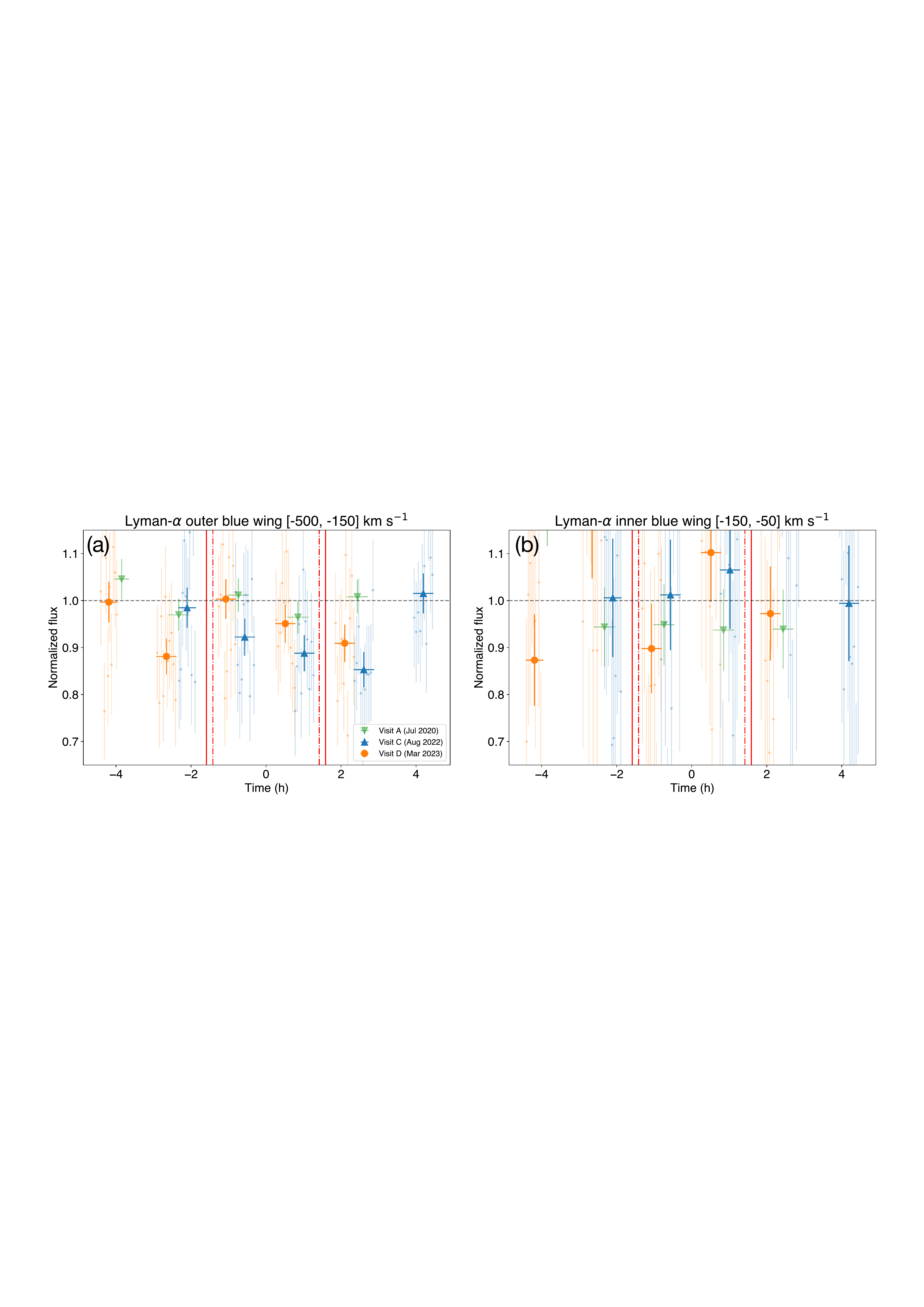}
    \caption{{\bf Lyman-$\alpha$ blue wing transit light curve of DS Tuc Ab.} The fluxes are normalized to an out-of-transit baseline defined in Section 4.2. The vertical full lines represent the first and last transit contact times, while the dashed vertical lines correspond to the second and third transit contact times. The semi-transparent data points show the stellar fluxes at the subexposure level, while opaque points represent the stellar flux integrated over the full HST orbit. We calculate light curves in two bandpasses: panel (a) represents high velocities towards the observer; panel (b) represents moderate velocities toward the observer. Data are presented as mean flux values $\pm$ standard deviation in both panels.}
    \label{fig:ed_fig1}
\end{figure}

\subsection{Light curves of other spectral lines: tracers of stellar activity}\label{sec:metals}

Besides Lyman-$\alpha$, the STIS/G140M spectra taken at central wavelength 1222~\AA\ contains three strong metal lines: Si\,{\sc iii} at 1206.5~\AA\ , N\,{\sc v} at 1238.8~\AA\  and N\,{\sc v} at 1242.8~\AA. Our observations also include the O\,{\sc v} line at 1218.3~\AA, which is superimposed on the Lyman-$\alpha$ red wing. We decided not to analyze the O\,{\sc v} time series because the technical complications in subtracting the variable Lyman-$\alpha$ red wing continuum far outweigh the low expectation of detecting such a highly-ionized species in the exosphere of a planet like DS~Tuc~Ab. We show the transit light curves of these lines in Extended Data Figure 3, where we broke down the Si\,{\sc iii} into two components: the blue wing between [-100, 0]~km\,s$^{-1}$ and the red wing between [0, +100]~km\,s$^{-1}$ in the stellar rest frame.

The metallic lines light curves are important tracers of stellar activity \citep{BJaffel2013, Loyd2014, DSantos2019b, Pineda2021, Loyd2023}. In our observations, we verify that the Si\,{\sc iii} and N\,{\sc v} line fluxes are consistent with a flat line (reduced $\chi^2$ of 1.05 and 1.46, respectively) in the three transits shown in Extended Data Figure 3. In particular, the full Si\,{\sc iii} line is stable within $\lesssim 10\%$ of the out-of-transit baseline flux.

In order to quantitatively test whether the signal observed in Lyman-$\alpha$ is caused by stellar activity, we searched for correlations between the absolute Lyman-$\alpha$ red wing flux and the absolute line fluxes of Si\,{\sc iii}, N\,{\sc v} and the Lyman-$\alpha$ outer blue wing -- this is the same technique used in Dos Santos et al. \citep{DSantos2019b}. We found no statistically significant correlations between the Lyman-$\alpha$ red wing fluxes and N\,{\sc v} doublet lines nor the Lyman-$\alpha$ outer blue wing, with Spearman-$r$ coefficients of 0.07, 0.02 and 0.10, respectively, and corresponding p-values of 0.39, 0.89 and 0.22. For the correlation between Lyman-$\alpha$ red wing and Si\,{\sc iii} fluxes, we found them to be only marginally correlated with a Spearman-$r$ coefficient of 0.17 and a corresponding p-value of 0.04. For comparison, Dos Santos et al. \citep{DSantos2019b} found that stellar activity variability caused the FUV emission line fluxes of GJ~436 to be correlated with a Peason-$r$ coefficient $> 0.7$. We present correlation plots in Extended Data Figure 2.

\begin{figure}[h]
    \centering
    \includegraphics[trim=70mm 300mm 70mm 300mm, width=0.99\linewidth]{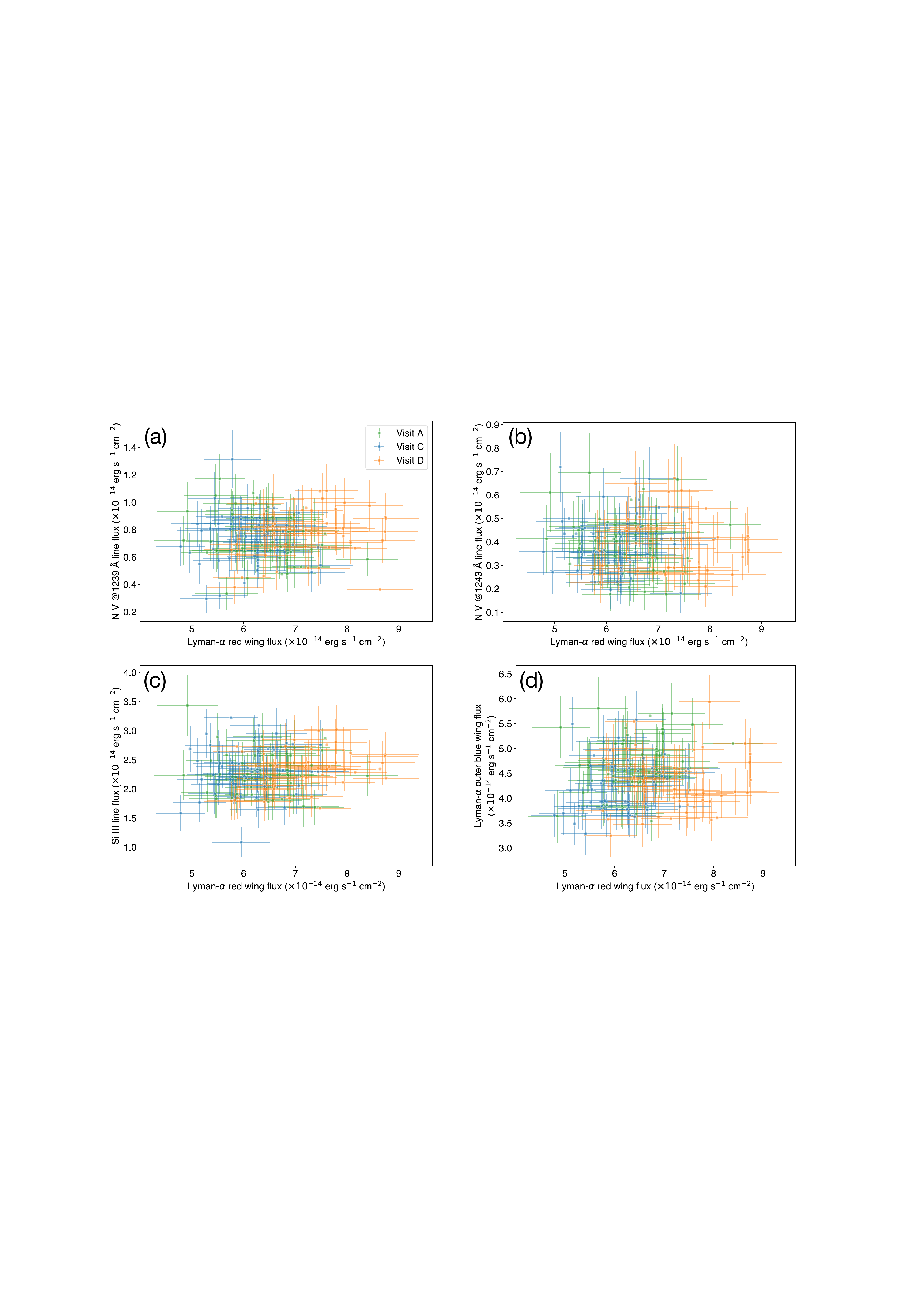}
    \caption{{\bf Correlation plots for diagnosing stellar activity modulation.} The Lyman-$\alpha$ red wing fluxes are compared to N V (panels a and b), Si III (c), and the Lyman-$\alpha$ outer blue wing (d). We found no strong correlation between the observed fluxes, providing evidence that the signals observed in the Lyman-$\alpha$ red wing are likely not related to stellar activity. Data are presented as mean flux values $\pm$ standard deviation in all panels.}
    \label{fig:ed_fig2}
\end{figure}

\begin{figure}
    \centering
    \includegraphics[trim=70mm 150mm 70mm 150mm, width=0.99\linewidth]{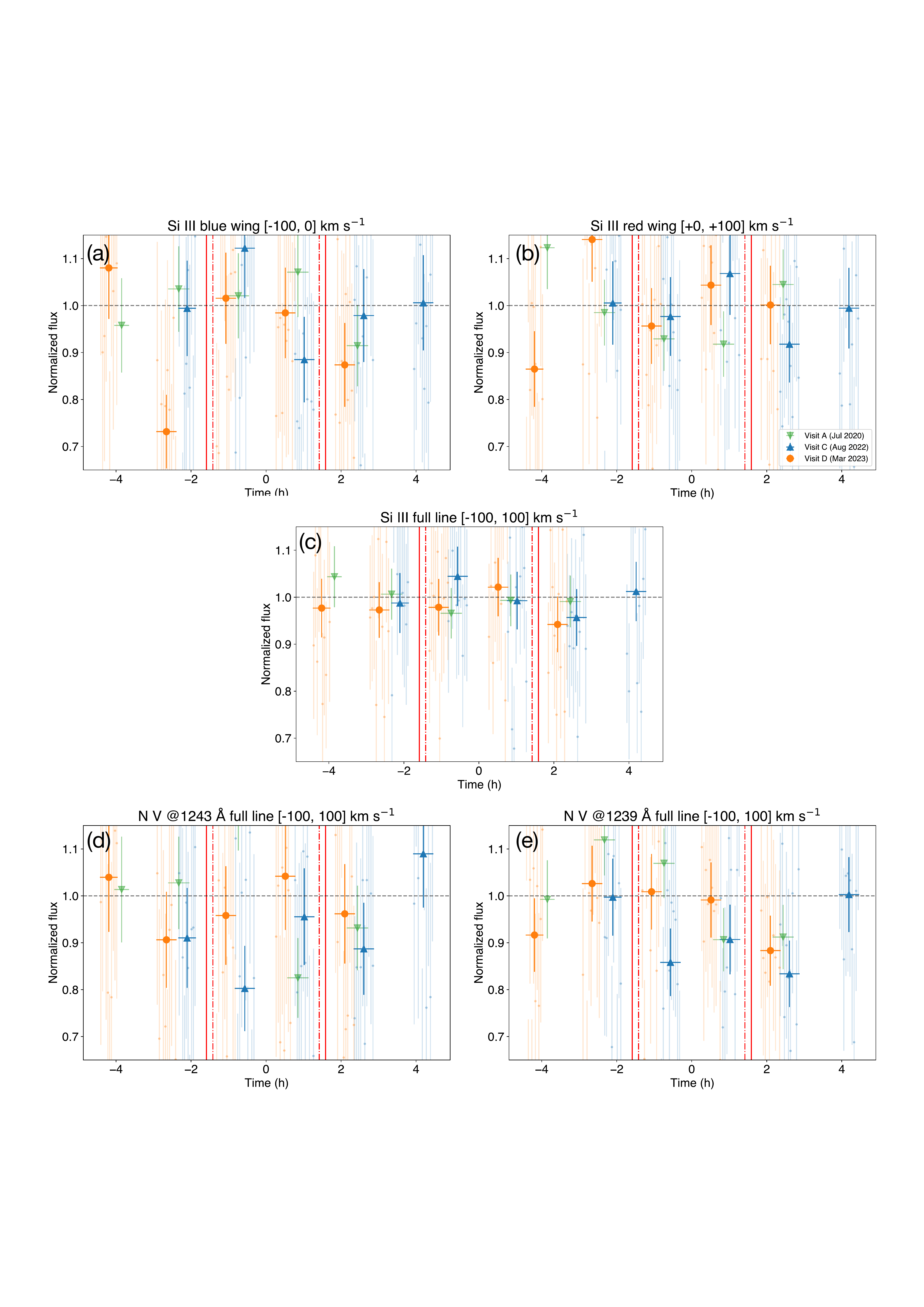}
    \caption{{\bf Transit light curve of DS Tuc Ab in the metal lines observable with HST/STIS.} The spectral features analyzed are Si III (panels a-c) and N V (panels d and e). The fluxes are normalized to an out-of-transit baseline defined in Section 4.2. The vertical full lines represent the first and last transit contact times, while the dashed vertical lines correspond to the second and third transit contact times. The semi-transparent data points show the stellar fluxes at the subexposure level, while opaque points represent the stellar flux integrated over the full HST orbit. Data are presented as mean flux values $\pm$ standard deviation in all panels.}
    \label{fig:ed_fig3}
\end{figure}

\subsection{Plausible parameter space for the magnetic star-planet interaction}\label{sec:parameter_space}

The stellar magnetic field will dynamically impact the planetary material when the stellar wind magnetic pressure exceeds the pressure of the planetary outflow. At the stellar magnetospheric radius where these two pressures balance $r_m$, any material tied to the rotating magnetic field lines experiences an effective force $\mathbf{g}_{\rm eff}= \mathbf{g} + \mathbf{g_c}$, equal to the sum of the gravitational attraction $\mathbf{g}=-GM_\star/r^2 \mathbf{e}_r$ and the centrifugal repulsion $\mathbf{g}_c=r\Omega^2_\star \mathbf{e}_\rho$, where $\mathbf{e}_r$ and $\mathbf{e}_\rho$ are radial unit vectors in spherical and cylindrical coordinate systems, respectively. The net force per unit mass along magnetic field lines is then $g_{\rm eff}=\mathbf{g}_{\rm eff} \cdot \mathbf{b}$, where $\mathbf{b}$ is the stellar magnetic field unit vector. Assuming a radial magnetic field, the effective gravity in the equatorial plane becomes

\begin{equation}\label{eq:1}
    g_{\rm eff} = -[\Omega_K (r_m)]^2 r_m + \Omega^2_\star r_m = [\Omega_K (r_m)]^2 r_m (\omega_s^2-1) {\rm ,}
\end{equation}where $\omega_s$ is the fastness parameter, defined as the ratio between the angular velocity of the star $\Omega_\star$ and the Keplerian angular velocity at $r_m$, $\Omega_K(r_m)$. The fastness parameter can be also written in terms of the co-rotation radius $r_{\rm cor}$, where the angular velocity of the star matches the Keplerian angular velocity \citep[][]{Romanova2018}:

\begin{equation}\label{eq:2}
    \omega_s = \frac{\Omega_\star}{\Omega_K(r_m)}=\left(\frac{r_m}{r_{\rm cor}}\right)^{3/2} {\rm .}
\end{equation}

Equations \eqref{eq:1} and \eqref{eq:2} show that accretion is favorable when the magnetosphere spins down the planetary material, i.e. $r_m \lesssim r_{\rm cor}$ or $\omega_s<1$. The co-rotation radius of DS~Tuc~A lies at $r_{\rm cor} = 0.0388$~au, while the orbital distance of the planet is $a_p = 0.0795$~au. Therefore, accretion of planetary material onto the star can only occur if the planetary outflow is strong enough to push $r_m$ to be inside the co-rotation radius $r_{\rm cor}$. The stellar magnetospheric radius can be estimated by balancing the stellar magnetic pressure with the total pressure of the accreting material from the planet \citep[][]{Romanova2015}:

\begin{equation}\label{eq:3}
    \frac{B^2}{8\pi} = p_{\rm ram,pl} + p_{\rm th,pl} {\rm ,}
\end{equation}where $ p_{\rm ram,pl}$ and $p_{\rm th,pl}$ are the ram and thermal pressure of the planetary outflow, respectively. Assuming a spherically symmetric outflow up to the Roche radius $R_{\rm Roche}$, we can write the right side of Equation \eqref{eq:3} as

\begin{equation}\label{eq:4}
    P_{\rm pl}(R_{\rm Roche})=p_{\rm ram,pl} + p_{\rm th,pl} = \frac{\dot{M}_{\rm pl}}{4\pi R^2_{\rm Roche}}\left(  c_{\rm s,pl} + \frac{k_B T_{\rm pl}}{\mu m_p c_{\rm s,pl}}\right){\rm ,}
\end{equation}where $\dot{M}_{\rm pl}$ is the mass-loss rate of the planet, $c_{\rm s,pl}$ is the sound speed of the planetary outflow, $k_B$ is the Boltzmann constant, $m_p$ is the proton mass, $T_{\rm pl}$ is the temperature of the planetary outflow, and $\mu$ its mean molecular weight. Using the planetary escape rates, temperature and sound speed calculated previously with ATES, the total pressure of the planetary outflow $P_{\rm pl}(R_{\rm Roche}) \approx 1.6 \times 10^{-4}\,$~dyn\,cm$^{-2}$ for a planetary mass of 14.4~M$_\oplus$ \citep[upper limit measured by Benatti et al.][]{Benatti21} and $P_{\rm pl}(R_{\rm Roche}) \approx 3.5 \times 10^{-3}\,$~dyn\,cm$^{-2}$ for a typical planetary mass of 5~M$_\oplus$ for an exo-Neptune. These values correspond to the dotted and dashed lines in Figure \ref{fig:fig3}, respectively.

To compare the pressure of the planetary outflow with the stellar wind magnetic pressure we use the stellar wind model of DS~Tuc~A presented by Bellotti et al. \citep{Bellotti2026}. This model is based on Zeeman-Doppler imaging reconstructions of the large-scale magnetic field of the star, which yield a mean surface field of 64 G. A slice of this model in the orbital plane is shown in the left panel of Figure \ref{fig:fig3}, where the color scale indicates the magnetic field strength of the stellar wind. Using the magnetic field strength derived from the model, we compute the stellar wind magnetic pressure at both the orbital radius (brown circle) and the co-rotation radius (white circle). The pressure profiles are shown in the right panel of Figure \ref{fig:fig3}, where the horizontal dashed and dotted line indicate $P_{\rm pl}(R_{\rm Roche})$ assuming two values of planetary mass. For $M_{\rm pl}=5$~M$_\oplus$, the stellar wind magnetic pressure is larger than the pressure of the planetary outflow, implying $r_m > r_{\rm cor}$ over the entire orbit. This is not the case for $M_{\rm pl}=14.4$~M$_\oplus$, where $r_m < r_{\rm cor}$ over most of the orbit. However, there are regions of reduced magnetic field strength at the longitudes separating opposite magnetic polarities, near the current sheet. In the longitudes where the field weakens, $P_{\rm pl}(R_{\rm Roche}) > B^2/8\pi$, suggesting that the planetary outflow can overcome the local magnetic pressure and propagate inward toward the star. In these regions, a stream of planetary material might travel downstream until $r_m < r_{\rm cor}$, after which it can be accreted onto the star along stellar magnetic field lines. This hypothesis is illustrated schematically in Figure \ref{fig:fig4}. In the regime where the stellar magnetosphere does not rotate faster than the accreting material, magneto-hydrodynamic simulations of atmospheric escape in hot Jupiters show that the magnetospheric accretion scenario is possible \citep{DYates2019}.

Based on the adopted stellar wind model \citep{Bellotti2026}, episodic accretion is predicted to occur over approximately 7\,\% of the orbit for an assumed planetary mass of 14.4~M$_\oplus$, and over the entire orbit for an assumption of 5~M$_\oplus$ (green regions in the right panel of Figure \ref{fig:fig3}). The first case represents a small fraction of the orbit, and it would be unlikely to observe episodic accretion during two of the three observed transits under these stellar conditions. Thus, our results are consistent with a planet's mass lower than the 14.4~M$_\oplus$ upper limit. In addition, the adopted stellar wind model is based on a 2025 spectropolarimetric campaign, while the atmospheric escape detections were obtained in 2022 and 2023. The large-scale magnetic field, and consequently the stellar wind properties, are expected to evolve with stellar activity. In this regard, King et al. \citep{King2025} reported evidence for a monotonic decline of the stellar X-ray luminosity by nearly a factor of two over an eight-month interval in 2022, suggesting that DS~Tuc~A may undergo significant long-term activity variations. Next, we illustrate the sensitivity of our proposed scenario to such changes in stellar activity.

A variation in the stellar X-ray luminosity affects (i) the mass-loss rate of the planet, and (ii) the large scale magnetic field of the star:\\
(i) - Adopting equation (3) from Sanz-Forcada \citep{SForcada2011}, a factor of two decrease in the X-ray luminosity $L_{\rm X}$ reduces the XUV flux received by the planet $F_{\rm XUV}$  by a factor of 0.55. Assuming that the planet remains in the recombination-limited escape regime ($\dot{M}\propto F_{\rm XUV}^{1/2}$), which is expected given the intense XUV irradiation received by DS~Tuc~Ab, the planetary mass-loss rate would decrease from $9.3 \times 10^{11}$~g\,s$^{-1}$ to $6.9 \times 10^{11}$~g\,s$^{-1}$ for $M_{\rm pl}=14.4$~M$_\oplus$.\\
(ii) - Using the relation found in Vidotto \citep{Vidotto2014}, $L_{\rm X}\propto \langle B \rangle^{1.61}$, a factor of two decrease in X-ray luminosity $L_{\rm X}$ would correspond to a reduction of the mean large-scale stellar magnetic field $\langle B \rangle$ from 64 G to 42 G.\\ 
Scaling the stellar wind magnetic pressure  accordingly, we find that the orbital phase interval allowing episodic accretion increases from approximately 7\,\% to about 14\,\% of the orbit. Similarly, decreasing the X-ray luminosity by a factor of three would increase the favorable interval to almost a third of the orbit (31\,\%). Even larger decreases in stellar X-ray luminosity would allow episodic accretion over the entire orbit. This simple scaling analysis shows that relatively modest variations in stellar magnetic activity can substantially alter the fraction of the orbit where episodic accretion is expected to occur. Therefore, future simultaneous monitoring of stellar activity indicators together with repeated transit observations would provide a direct test of the proposed scenario.

Finally, the stellar wind must also be sufficiently weak not to confine the escaping planetary material below the sonic point. This is just a limit on the strength of the stellar mass-loss rate $\dot{M}_*$, namely that $P_{\rm ram,star} < P_{\rm ram,pl}$. This translates to the following condition:

\begin{equation}
    \frac{\dot{M}_\star}{4 \pi a_{\rm pl}^2 u_{\rm sw}}(u_{\rm sw}^2 + u_{\rm Kep}^2) < \frac{\dot{M}_{\rm pl} c_{\rm s,pl}}{4 \pi R_{\rm s,pl}^2} \mathrm{,}
\end{equation}where $u_{\rm sw}$ is the stellar-wind speed, $R_{\rm s,p}$ is the radius at the planet's sonic point, $u_{\rm Kep}$ is the Keplerian velocity of the planet, and we have approximated the planetary wind to have a velocity of its sound speed $c_{\rm s,pl}$. We use the planet's wind properties from the ATES model \citep{Caldiroli2021} calculated previously. Modeling the stellar wind as a Parker wind with coronal temperatures $2-20\,$MK, we obtain an upper limit of $\sim 8 -40\times 10^{-11}$ $M_{\odot}\,\rm yr^{-1}$. The stellar wind mass-loss rate of DS~Tuc~A derived in Bellotti et al. \citep{Bellotti2026} is $4.4 \times 10^{-13}$~M$_\odot$\,yr$^{-1}$, which lies well below the upper limit we infer.

\subsection{EUV spectrum reconstruction}\label{sec:euv}

In addition to the STIS observations reported here, the host star DS~Tuc~A was observed with the Cosmic Origins Spectrograph (COS) aboard \emph{HST} (program GO/DD-17305; PI: France), which gives us access to a wider wavelength range and thus more emission lines than those available to STIS. DS~Tuc~A was also observed with the Chandra X-ray Observatory (Proposal ID 23100502; PI: King), whose high spatial resolution allows us to resolve the fluxes of the individual components of the DS~Tuc binary system. Combined, these datasets enable the reconstruction of the stellar extreme-UV, or EUV, spectral energy distribution (SED), which is not observable due to ISM absorption and the lack of astronomy EUV observatory. The resulting high-energy spectrum of DS~Tuc~A is shown in the Figure \ref{fig:fig5}, panel b, and it also includes the reconstructed Lyman-$\alpha$ emission line, which is also absorbed by the ISM (see Methods \ref{sec:reconstruction}).

We used the Differential Emission Measure \citep{Mariska1992, Warren1998}, or DEM, to estimate the EUV spectrum of DS~Tuc~A \citep{Duvvuri2021, Feinstein2022, Duvvuri2023}. A detailed description of this analysis was published in France et al. \citep{France2025}. In short, this methodology consists of fitting a DEM polynomial function (which describes the density and temperature structure of the star along the line of sight between the chromosphere and the corona) across a range of temperatures by using different emission lines in X-rays and FUV spectra. Each emission line is formed over a particular range of temperatures and locally constrains the DEM fitting, so the combination of FUV lines formed at transition region temperatures and coronal X-ray emission spans the temperatures relevant to forming the EUV. The DEM function is then combined with atomic data from \texttt{CHIANTI v10.1} \citep{Dere1997, DelZanna2021} to reconstruct the unobserved EUV spectrum. 

The lack of EUV data means that a significant range of temperatures between $10^{5.5}$ -- $10^{6.5}$~K is completely unconstrained. The implementation developed deals with this by assuming a 5th degree Chebyshev polynomial functional form for the DEM and the existence of a paramaterizable average systematic uncertainty due to unknown uncertainties in the atomic data and all underlying assumptions \citep{Duvvuri2021}. The polynomial degree offers limited flexibility across unconstrained temperatures and the systematic uncertainty parameter defines a minimum uncertainty on the DEM's predictions estimated from its ability to match the observed data. 

\subsection{Lyman-$\alpha$ reconstruction}\label{sec:reconstruction}

Since the ISM is rich in neutral H, it efficiently absorbs the core of the Lyman-$\alpha$ line for any star besides the Sun, resulting in a double-peaked profile. In order to reconstruct the intrinsic Lyman-$\alpha$ profile of DS~Tuc~A, we utilize a technique that has extensively been used in previous studies \citep[][]{France2013, Bourrier2015, Bourrier17, Bourrier18, Youngblood2021}. The stellar intrinsic emission, self-absorption and ISM absorption are modeled as Voigt profiles, which are then multiplied to obtain the observable stellar Lyman-$\alpha$ profile. This is then convolved with STIS line spread function (LSF, as derived by Bourrier et al. \citep{Bourrier17}), and fit to the measured Lyman-$\alpha$ line in Visit A, which does not show planetary or flare signals. The model is oversampled in wavelength, and rebinned over the STIS spectral table after convolution. DS~Tuc~A Lyman-$\alpha$ line profile has broad wings, so that the fit was performed over $\pm$1400\,km\,s$^{-1}$ in the star rest frame. This range includes the O V stellar emission line, which was thus included in the model as a Gaussian profile (Supplementary Figure 5). Given the brightness of DS~Tuc~A Lyman-$\alpha$ line, only a small range in the core of the line had to be excluded due to the saturated ISM absorption and airglow contamination. We used \textsc{emcee} Markov chain Monte Carlo (MCMC) approach to sample the posterior distributions (PDFs) of the free parameters describing the model. Best-fit parameter values are set to the median of their PDFs, and their 1$\sigma$ uncertainty ranges are defined using highest density intervals \citep{Bourrier18}.

A Gaussian profile for the intrinsic stellar Lyman-$\alpha$ line cannot reproduce its broad wings. Comparison of the Bayesian Information Criterion for the fits performed with a single-peaked Voigt profile (251) and a double-peaked Voigt profile (256) favored the former, which was adopted as our final model. Our fit yields only an upper limit for the unitless self-absorption parameter \citep{Youngblood2022}: $p < 0.3$ at 95\% confidence. We retrieve a systemic radial velocity (rv) of 7.8$\stackrel{+1.7}{_{-1.5}}$\,km\,s$^{-1}$ for the DS~Tuc~A system, in excellent agreement with the value of 7.8$\pm$0.2\,km\,s$^{-1}$ from the spectroscopic binary survey SACY \citep{Zuniga2021}. The broadening temperatures (0.96$\pm$0.07\,MK; 1.17$\stackrel{+0.48}{_{-0.69}}$\,MK) and total fluxes at 1\,au from the star (46.6$\stackrel{+3.3}{_{-3.4}}$; 0.172$\stackrel{+0.025}{_{-0.026}}$\,erg\,cm$^{-2}$\,s$^{-1}$) derived from the intrinsic Lyman-$\alpha$ and O\,{\sc v} lines, respectively, provide useful information about the transition region and corona of DS~Tuc~A. The theoretical absorption profile of the ISM along the line of sight (LOS) is defined by the log$_{10}$ column density of neutral hydrogen (18.80$\stackrel{+0.04}{_{-0.03}}$\,dex[cm$^{-2}$]), its temperature (5591$\stackrel{+3591}{_{-2231}}$\,K), and heliocentric rv (-7.9$\pm$1.1\,km\,s$^{-1}$). The D\,{\sc i}/H\,{\sc i} ratio was set to 1.5$\times$10$^{-5}$\ \citep{Wood2004, Hebrard2003, Linsky2006}. The LISM kinematic calculator \citep{Redfield2008} (available in \url{http://sredfield.web.wesleyan.edu/}) predicts that the line of sight (LOS) toward DS~Tuc~A crosses the LIC and Vel cloud, with respective heliocentric rv of -5.2$\pm$1.4 and -3.1$\pm$0.8\,km\,s$^{-1}$, suggesting that the LIC Cloud is the dominant ISM opacity source.

\subsection{Detection of a large FUV stellar flare}\label{sec:flare}
Visit B of our observations was affected by a guide star failure in its first two orbits and did not open the instrument's shutter. The remaining three orbits of this visit did expose and, incidentally, the fourth orbit observed a large FUV flare in the host star DS~Tuc~A (see left panel of Figure \ref{fig:fig5}). We measured the metrics of this flare using the same technique as detailed in Loyd et al. \citep{Loyd2018} in detected emission lines, the pseudocontinuum (wavelengths between strong detected lines), and approximately the full bandpass (labelled FUV$_{140}$), 1196.0—1248.5~\AA, excluding 1215.4—1215.9~\AA\ due to airglow contamination. Our results are shown in the Supplementary Table 1 and Supplementary Figure 6. In the context of FUV stellar flares, this is among the few most energetic observed, both in absolute and relative energy \citep{Hawley1991, Loyd2018hazmat, Loyd2018, Froning2019, Bourrier2021, Macgregor2021}. Such energetic flares have been predominantly observed on M~dwarf stars, unlike DS~Tuc~A, as these have been the main targets of FUV monitoring. In an absolute sense, DS~Tuc~A's flare emitted an observed $6.63\pm0.22\times10^{31}$~erg in the 1196.0—1248.5~\AA\ band. This is a lower limit of the true energy in that band due to ISM absorption of the Lyman-$\alpha$ line center. In a relative sense, the flare's energy equates to $\sim$10$^3$~s of quiescent emission from the star in the full band and $\sim$10$^4$~s in C\,{\sc iii}, a line particularly sensitive to flares \citep{Loyd2018, Feinstein2022}. 

Flares can potentially increase the X-ray and extreme ultraviolet (XUV) emission incident on DS~Tuc~A~b and other planets in the system, influencing both their rate of atmospheric escape and the ionization state of hydrogen in the outflow, and affecting transit observations \citep[e.g.][]{Hazra2022}. In the observed band over the course of the observations, DS~Tuc~A's flare increased emission by 3.3\%. Flares of similar or larger energy can be expected to occur at a rate of 2—8~d$^{-1}$ (16-84\% confidence interval) based on the cumulative exposure time in which one flare was caught. This FUV flare rate is consistent to the X-rays rates inferred by Pillitteri et al. \citep{Pillitteri2022} and King et al. \citep{King2025}. It is possible flares like the one observed are associated with coronal mass ejections (CMEs) and stellar energetic particle events (StEPs) as flares are on the Sun; however, the CME and StEP behaviors of active stars with magnetic field strengths, magnetic geometries, and rotation rates differing from the Sun's remain highly uncertain \citep[][]{AGomez2018}. 

\subsection{Reconnection-driven magnetic interactions}\label{sec:disc}

We note that episodic accretion can also occur in magnetospheric-disc interactions in the propeller regime, when $r_m > r_{\rm cor}$ \citep[][]{Romanova2018}. In the context of star-planet magnetic interactions, the physical mechanism is likely different because there is no accretion disc. Instead, a possible way to temporarily overcome the centrifugal barrier is through local changes in the magnetic topology driven by magnetic reconnection between stellar and planetary field lines at the edge of the planetary magnetosphere. 
We would like to estimate the typical rate of energy release if these were to occur. Adopting the formalism of Lanza \citep{Lanza2012}, the power dissipated by the reconnection process is

\begin{equation}
    P_{\rm REC} \simeq \frac{\gamma}{4} B(a_p)^{4/3} \Delta u B_p^{2/3}, 
\end{equation}where $\Delta u$ is the relative velocity between the stellar wind and the planet, $B(a_p)$ is the stellar magnetic field strength at the orbital distance of the planet, $B_p$ is the polar magnetic field strength of the planet, and $\gamma \in [0,1]$ is a reconnection efficiency parameter that depends on the relative orientation of both fields. Taking the maximum values from our stellar wind model ($\max B(a_p) = 0.037\,$G, $\max \Delta u = 480 \,$km/s), and adopting a best-case reconnection efficiency of $\gamma=1$, the maximum power released in the reconnection scenario is $P_{\rm REC} \simeq 2 \times 10^{24} B_p^{2/3}\,$ erg/s. This results in $P_{\rm REC} \simeq 2-40 \times 10^{24}\,$erg/s for planetary magnetic field strengths in the range $1-100\,$G.

We can use the power $P_{\rm REC}$ to estimate the torque associated with the magnetic reconnection events $\tau$. The rotational energy of the star changes as $\frac{dE_{\rm rot}}{dt}=\Omega_\star \tau$, while the orbital energy of the planet changes as $\frac{dE_{\rm orb}}{dt}=-\Omega_K \tau$. Assuming that the difference between the two is entirely dissipated through reconnection (i.e. $P_{\rm REC}\approx|\frac{dE_{\rm rot}}{dt}-\frac{dE_{\rm orb}}{dt}|$), we obtain

\begin{equation}
    |\tau| \approx \frac{P_{\rm REC}}{|\Omega_\star - \Omega_K|}.
\end{equation}

For the range of planetary magnetic fields considered above, this results in $|\tau| \simeq 1-20 \times 10^{29}$ erg. This is at least two orders of magnitudes lower than the stellar wind torque derived in Bellotti et al. \citep{Bellotti2026} ($1.2 \times 10^{32}$ erg), indicating that magnetic reconnection is unlikely to have a significant impact on the long-term angular momentum evolution of the star. If such reconnection events occur, they could result in enhanced stellar activity at the orbital frequency of the planet $1/P_{\rm orb}=0.12 \,\,\rm days^{-1}$, provided that the planet remains in the sub-Alfvénic region of the stellar wind. Future searches for orbitally-modulated chromospheric or coronal variability could provide an observational test of this hypothesis. Ultimately, dedicated simulations would be required to test whether such a reconnection mechanism can trigger such accretion episodes.

\endgroup
\backmatter

\section*{Declarations}

\begin{itemize}

\item Data availability: The \emph{Hubble Space Telescope} (\emph{HST}) data are openly available in the Mikulski Archive for Space Telescopes (MAST), which is maintained by the Space Telescope Science Institute (STScI), and the \emph{HST} data used in this study can be obtained in the following DOI: \href{https://doi.org/10.17909/w2ca-y646}{10.17909/w2ca-y646} \citep{Program_DOI}. The post-processed HST data and the reconstructed XUV spectrum of DS Tuc A are available in the following DOI: \href{https://doi.org/10.5281/zenodo.22778164}{10.5281/zenodo.22778164} \citep{dos_santos_2026_22778164}. The \emph{Chandra} data can be obtained in the Chandra Data Archive (\url{https://cda.harvard.edu/chaser/}). The solar minimum spectrum was obtained between March 25 and April 16, 2008. It is a combination of data from the Solar EUV experiment (SEE) \citep{Woods2005}, the Rocket prototype SDO EVE \citep{Chamberlin2009} and the Solar Radiation and Climate Experiment (SORCE) \citep{Rottman2005}, and was retrieved from the LASP Interactive Solar IRradiance Datacenter (LISIRD); DOI: \href{https://doi.org/10.25980/L27Z-XD34}{10.25980/L27Z-XD34} \citep{LISIRD}.

\item Code availability: The \emph{HST} time series analysis code is publicly available on GitHub (\url{https://github.com/ladsantos/sunburn}). The atmospheric escape modeling tool ATES is publicly available on GitHub (\url{https://github.com/AndreaCaldiroli/ATES-Code}). The light curves presented in this manuscript can be reproduced using the post-processed data (see Data Availability) and the Jupyter notebooks available in the following GitHub repository: \url{https://github.com/ladsantos/DS_Tuc_Ab-HST-analysis-notebooks}. 

\item Acknowledgements:
LADS acknowledges the helpful comments of Keighley Rockcliffe on this manuscript and the kind contribution of Jorge Sanz-Forcada with the high-energy spectrum of $\iota$~Hor. We are thankful for the instrument support provided by the \emph{HST}/STIS team and acknowledge the often-overlooked labor of the custodial, facilities and security staff at STScI -- this research would not be possible without them. This research is based on observations made with the NASA/ESA Hubble Space Telescope. STScI is operated by the Association of Universities for Research in Astronomy, Inc. under NASA contract NAS 5-26555. This research made use of the NASA Exoplanet Archive, which is operated by the California Institute of Technology, under contract with the National Aeronautics and Space Administration under the Exoplanet Exploration Program. CHIANTI is a collaborative project involving George Mason University, the University of Michigan (USA), University of Cambridge (UK) and NASA Goddard Space Flight Center (USA). The scientific results reported in this article are based on observations made by the Chandra X-ray Observatory and by the Solar Radiation and Climate Experiment. This study uses the Python packages NumPy \citep{harris2020array}, SciPy \citep{2020SciPy-NMeth}, Astropy \citep{Astropy13, Astropy18}, Jupyter \citep{jupyter}, and Matplotlib \citep{Hunter:2007}.

\item Funding statement: LADS and JDL acknowledge funding from program HST-GO-16723, awarded by the Space Telescope Science Institute (STScI). This project received funding from the European Research Council (ERC) under the European Union's Horizon 2020 research and innovation programme (project \textsc{Four Aces} grant agreement No 724427; project ASTROFLOW, grant agreement No 817540; project \textsc{Spice Dune}, grant agreement No 947634; project \textsc{PEVAP}, grant agreement No. 853022), and it has partially been carried out in the frame of the National Centre for Competence in Research PlanetS supported by the Swiss National Science Foundation (SNSF). JEO is supported by a Royal Society University Research Fellowship. AAV and AP acknowledge funding from the Dutch Research Council (NWO), with project number VI.C.232.041 of the Talent Programme Vici. ML acknowledges support of the Swiss National Science Foundation under grant number PCEFP2\_194576. V.S.A. acknowledges support from the NASA GSFC Sellers Exoplanet Environments Collaboration (SEEC), which is funded by the NASA Planetary Science Division’s Internal Scientist Funding Model (ISFM), NASA’s Astrophysics Theory Program grant \#80NSSC24K0776, HST-GO-15825.004-A. This work made use of data acquired as part of HST GO-17305 and KF was supported by the associated grant to the University of Colorado at Boulder. SB acknowledges funding by the Dutch Research Council (NWO) under the project ``Exo-space weather and contemporaneous signatures of star-planet interactions" (with project number OCENW.M.22.215 of the research programme "Open Competition Domain Science- M"). 

\item Author contributions: LADS designed the experiment as the Principal Investigator of the \emph{HST}/STIS programs, led the the analysis of the time series observations, led the manuscript elaboration and interpretation of all results. AP, AAV, SB and JEO developed theoretical frameworks to support the hypothesis of magnetic star-planet interaction. GMD performed the reconstruction of the extreme-ultraviolet spectrum of the host star. ROPL analyzed the FUV flare observed in one of the \emph{HST}/STIS visits.  VB performed the reconstruction of the intrinsic Lyman-$\alpha$ emission of the host star. GWK measured the X-rays spectrum of the host star. KF and VA are, respectively, Principal Investigator and co-Investigator of the related \emph{HST}/COS program and contributed to the reconstruction of the extreme-ultraviolet spectrum of the host star. DE, ML, JDL and LDN contributed to the elaboration of the observing proposal submitted to \emph{HST} in Cycles 27 and 29. All authors contributed to the preparation of this manuscript and have read and agreed with its contents.

\item Conflict of interest/Competing interests: The authors declare no competing interests. 

\end{itemize}



\begin{thebibliography}{10}
\expandafter\ifx\csname url\endcsname\relax
  \def\url#1{\burl{#1}}\fi
\expandafter\ifx\csname urlprefix\endcsname\relax\def\urlprefix{URL }\fi
\providecommand{\bibinfo}[2]{#2}
\providecommand{\eprint}[2][]{\url{#2}}
\providecommand{\doi}[1]{\url{https://doi.org/#1}}
\bibcommenthead

\bibitem{Jackson12}
\bibinfo{author}{{Jackson}, A.~P.}, \bibinfo{author}{{Davis}, T.~A.} \& \bibinfo{author}{{Wheatley}, P.~J.}
\newblock \bibinfo{title}{{The coronal X-ray-age relation and its implications for the evaporation of exoplanets}}.
\newblock \emph{\bibinfo{journal}{Mon.\ Not.\ R.\ Astron.\ Soc.}} \textbf{\bibinfo{volume}{422}}, \bibinfo{pages}{2024--2043} (\bibinfo{year}{2012}).

\bibitem{Owen13}
\bibinfo{author}{{Owen}, J.~E.} \& \bibinfo{author}{{Wu}, Y.}
\newblock \bibinfo{title}{{Kepler Planets: A Tale of Evaporation}}.
\newblock \emph{\bibinfo{journal}{Astrophys.\ J.}} \textbf{\bibinfo{volume}{775}}, \bibinfo{pages}{105} (\bibinfo{year}{2013}).

\bibitem{David16}
\bibinfo{author}{{David}, T.~J.} \emph{et~al.}
\newblock \bibinfo{title}{{A Neptune-sized transiting planet closely orbiting a 5-10-million-year-old star}}.
\newblock \emph{\bibinfo{journal}{Nature}} \textbf{\bibinfo{volume}{534}}, \bibinfo{pages}{658--661} (\bibinfo{year}{2016}).

\bibitem{Mann17}
\bibinfo{author}{{Mann}, A.~W.} \emph{et~al.}
\newblock \bibinfo{title}{{Zodiacal Exoplanets in Time (ZEIT). IV. Seven Transiting Planets in the Praesepe Cluster}}.
\newblock \emph{\bibinfo{journal}{Astron.\ J.}} \textbf{\bibinfo{volume}{153}}, \bibinfo{pages}{64} (\bibinfo{year}{2017}).

\bibitem{Ciardi18}
\bibinfo{author}{{Ciardi}, D.~R.} \emph{et~al.}
\newblock \bibinfo{title}{{K2-136: A Binary System in the Hyades Cluster Hosting a Neptune-sized Planet}}.
\newblock \emph{\bibinfo{journal}{Astron.\ J.}} \textbf{\bibinfo{volume}{155}}, \bibinfo{pages}{10} (\bibinfo{year}{2018}).

\bibitem{Newton19}
\bibinfo{author}{{Newton}, E.~R.} \emph{et~al.}
\newblock \bibinfo{title}{{TESS Hunt for Young and Maturing Exoplanets (THYME): A Planet in the 45 Myr Tucana-Horologium Association}}.
\newblock \emph{\bibinfo{journal}{Astrophys.\ J.l}} \textbf{\bibinfo{volume}{880}}, \bibinfo{pages}{L17} (\bibinfo{year}{2019}).

\bibitem{Benatti19}
\bibinfo{author}{{Benatti}, S.} \emph{et~al.}
\newblock \bibinfo{title}{{A possibly inflated planet around the bright young star DS Tucanae A}}.
\newblock \emph{\bibinfo{journal}{Astron.\ Astrophys.}} \textbf{\bibinfo{volume}{630}}, \bibinfo{pages}{A81} (\bibinfo{year}{2019}).

\bibitem{Benatti21}
\bibinfo{author}{{Benatti}, S.} \emph{et~al.}
\newblock \bibinfo{title}{{Constraints on the mass and on the atmospheric composition and evolution of the low-density young planet DS Tucanae A b}}.
\newblock \emph{\bibinfo{journal}{Astron.\ Astrophys.}} \textbf{\bibinfo{volume}{650}}, \bibinfo{pages}{A66} (\bibinfo{year}{2021}).

\bibitem{Gaia22}
\bibinfo{author}{{Gaia Collaboration}} \emph{et~al.}
\newblock \bibinfo{title}{{Gaia Data Release 3. Summary of the content and survey properties}}.
\newblock \emph{\bibinfo{journal}{\aap}} \textbf{\bibinfo{volume}{674}}, \bibinfo{pages}{A1} (\bibinfo{year}{2023}).

\bibitem{Owen2023}
\bibinfo{author}{{Owen}, J.~E.} \emph{et~al.}
\newblock \bibinfo{title}{{The fundamentals of Lyman {\ensuremath{\alpha}} exoplanet transits}}.
\newblock \emph{\bibinfo{journal}{\mnras}} \textbf{\bibinfo{volume}{518}}, \bibinfo{pages}{4357--4371} (\bibinfo{year}{2023}).

\bibitem{Vidal03}
\bibinfo{author}{{Vidal-Madjar}, A.} \emph{et~al.}
\newblock \bibinfo{title}{{An extended upper atmosphere around the extrasolar planet HD209458b}}.
\newblock \emph{\bibinfo{journal}{Nature}} \textbf{\bibinfo{volume}{422}}, \bibinfo{pages}{143--146} (\bibinfo{year}{2003}).

\bibitem{Ehrenreich15}
\bibinfo{author}{{Ehrenreich}, D.} \emph{et~al.}
\newblock \bibinfo{title}{{A giant comet-like cloud of hydrogen escaping the warm Neptune-mass exoplanet GJ 436b}}.
\newblock \emph{\bibinfo{journal}{Nature}} \textbf{\bibinfo{volume}{522}}, \bibinfo{pages}{459--461} (\bibinfo{year}{2015}).

\bibitem{Lavie17}
\bibinfo{author}{{Lavie}, B.} \emph{et~al.}
\newblock \bibinfo{title}{{The long egress of GJ 436b's giant exosphere}}.
\newblock \emph{\bibinfo{journal}{Astron.\ Astrophys.}} \textbf{\bibinfo{volume}{605}}, \bibinfo{pages}{L7} (\bibinfo{year}{2017}).

\bibitem{Bourrier18}
\bibinfo{author}{{Bourrier}, V.} \emph{et~al.}
\newblock \bibinfo{title}{{Hubble PanCET: an extended upper atmosphere of neutral hydrogen around the warm Neptune GJ 3470b}}.
\newblock \emph{\bibinfo{journal}{Astron.\ Astrophys.}} \textbf{\bibinfo{volume}{620}}, \bibinfo{pages}{A147} (\bibinfo{year}{2018}).

\bibitem{Loyd2025}
\bibinfo{author}{{Loyd}, R.~O.~P.} \emph{et~al.}
\newblock \bibinfo{title}{{Hydrogen escaping from a pair of exoplanets smaller than Neptune}}.
\newblock \emph{\bibinfo{journal}{Nature}} \textbf{\bibinfo{volume}{638}}, \bibinfo{pages}{636--639} (\bibinfo{year}{2025}).

\bibitem{Bellotti2023}
\bibinfo{author}{{Bellotti}, S.} \emph{et~al.}
\newblock \bibinfo{title}{{The space weather around the exoplanet GJ 436b. I. The large-scale stellar magnetic field}}.
\newblock \emph{\bibinfo{journal}{\aap}} \textbf{\bibinfo{volume}{676}}, \bibinfo{pages}{A139} (\bibinfo{year}{2023}).

\bibitem{Vidotto2023}
\bibinfo{author}{{Vidotto}, A.~A.} \emph{et~al.}
\newblock \bibinfo{title}{{The space weather around the exoplanet GJ 436b. II. Stellar wind-exoplanet interactions}}.
\newblock \emph{\bibinfo{journal}{\aap}} \textbf{\bibinfo{volume}{678}}, \bibinfo{pages}{A152} (\bibinfo{year}{2023}).

\bibitem{Holmstrom2008}
\bibinfo{author}{{Holmstr{\"o}m}, M.} \emph{et~al.}
\newblock \bibinfo{title}{{Energetic neutral atoms as the explanation for the high-velocity hydrogen around HD 209458b}}.
\newblock \emph{\bibinfo{journal}{Nature}} \textbf{\bibinfo{volume}{451}}, \bibinfo{pages}{970--972} (\bibinfo{year}{2008}).

\bibitem{Bourrier17}
\bibinfo{author}{{Bourrier}, V.} \emph{et~al.}
\newblock \bibinfo{title}{{No hydrogen exosphere detected around the super-Earth HD 97658 b}}.
\newblock \emph{\bibinfo{journal}{Astron.\ Astrophys.}} \textbf{\bibinfo{volume}{597}}, \bibinfo{pages}{A26} (\bibinfo{year}{2017}).

\bibitem{Carolan2021a}
\bibinfo{author}{{Carolan}, S.}, \bibinfo{author}{{Vidotto}, A.~A.}, \bibinfo{author}{{Villarreal D'Angelo}, C.} \& \bibinfo{author}{{Hazra}, G.}
\newblock \bibinfo{title}{{Effects of the stellar wind on the Ly {\ensuremath{\alpha}} transit of close-in planets}}.
\newblock \emph{\bibinfo{journal}{Mon.\ Not.\ R.\ Astron.\ Soc.}} \textbf{\bibinfo{volume}{500}}, \bibinfo{pages}{3382--3393} (\bibinfo{year}{2021}).

\bibitem{DSantos2019b}
\bibinfo{author}{{Dos Santos}, L.~A.} \emph{et~al.}
\newblock \bibinfo{title}{{The Hubble PanCET program: an extensive search for metallic ions in the exosphere of GJ 436 b}}.
\newblock \emph{\bibinfo{journal}{Astron.\ Astrophys.}} \textbf{\bibinfo{volume}{629}}, \bibinfo{pages}{A47} (\bibinfo{year}{2019}).

\bibitem{Matsakos2015}
\bibinfo{author}{{Matsakos}, T.}, \bibinfo{author}{{Uribe}, A.} \& \bibinfo{author}{{K{\"o}nigl}, A.}
\newblock \bibinfo{title}{{Classification of magnetized star-planet interactions: bow shocks, tails, and inspiraling flows}}.
\newblock \emph{\bibinfo{journal}{Astron.\ Astrophys.}} \textbf{\bibinfo{volume}{578}}, \bibinfo{pages}{A6} (\bibinfo{year}{2015}).

\bibitem{DYates2019}
\bibinfo{author}{{Daley-Yates}, S.} \& \bibinfo{author}{{Stevens}, I.~R.}
\newblock \bibinfo{title}{{Hot Jupiter accretion: 3D MHD simulations of star-planet-wind interaction}}.
\newblock \emph{\bibinfo{journal}{Mon.\ Not.\ R.\ Astron.\ Soc.}} \textbf{\bibinfo{volume}{483}}, \bibinfo{pages}{2600--2614} (\bibinfo{year}{2019}).

\bibitem{Colombo2024}
\bibinfo{author}{{Colombo}, S.}, \bibinfo{author}{{Pillitteri}, I.}, \bibinfo{author}{{Petralia}, A.}, \bibinfo{author}{{Orlando}, S.} \& \bibinfo{author}{{Micela}, G.}
\newblock \bibinfo{title}{{The enigmatic dance of the HD 189733A system: A quest for accretion}}.
\newblock \emph{\bibinfo{journal}{Astron.\ Astrophys.}} \textbf{\bibinfo{volume}{683}}, \bibinfo{pages}{A226} (\bibinfo{year}{2024}).

\bibitem{King2025}
\bibinfo{author}{{King}, G.~W.} \emph{et~al.}
\newblock \bibinfo{title}{{Stellar X-Ray Variability and Planetary Evolution in the DS Tucanae System}}.
\newblock \emph{\bibinfo{journal}{Astrophys.\ J.}} \textbf{\bibinfo{volume}{980}}, \bibinfo{pages}{27} (\bibinfo{year}{2025}).

\bibitem{McCann2019}
\bibinfo{author}{{McCann}, J.}, \bibinfo{author}{{Murray-Clay}, R.~A.}, \bibinfo{author}{{Kratter}, K.} \& \bibinfo{author}{{Krumholz}, M.~R.}
\newblock \bibinfo{title}{{Morphology of Hydrodynamic Winds: A Study of Planetary Winds in Stellar Environments}}.
\newblock \emph{\bibinfo{journal}{Astrophys.\ J.}} \textbf{\bibinfo{volume}{873}}, \bibinfo{pages}{89} (\bibinfo{year}{2019}).

\bibitem{Carolan2021b}
\bibinfo{author}{{Carolan}, S.}, \bibinfo{author}{{Vidotto}, A.~A.}, \bibinfo{author}{{Hazra}, G.}, \bibinfo{author}{{Villarreal D'Angelo}, C.} \& \bibinfo{author}{{Kubyshkina}, D.}
\newblock \bibinfo{title}{{The effects of magnetic fields on observational signatures of atmospheric escape in exoplanets: Double tail structures}}.
\newblock \emph{\bibinfo{journal}{Mon.\ Not.\ R.\ Astron.\ Soc.}} \textbf{\bibinfo{volume}{508}}, \bibinfo{pages}{6001--6012} (\bibinfo{year}{2021}).

\bibitem{Presa2024}
\bibinfo{author}{{Presa}, A.}, \bibinfo{author}{{Driessen}, F.~A.} \& \bibinfo{author}{{Vidotto}, A.~A.}
\newblock \bibinfo{title}{{Atmospheric escape in hot Jupiters under sub-Alfv{\'e}nic interactions}}.
\newblock \emph{\bibinfo{journal}{Mon.\ Not.\ R.\ Astron.\ Soc.}} \textbf{\bibinfo{volume}{534}}, \bibinfo{pages}{3622--3636} (\bibinfo{year}{2024}).

\bibitem{Zhou2020}
\bibinfo{author}{{Zhou}, G.} \emph{et~al.}
\newblock \bibinfo{title}{{A Well-aligned Orbit for the 45 Myr-old Transiting Neptune DS Tuc Ab}}.
\newblock \emph{\bibinfo{journal}{Astrophys.\ J.l}} \textbf{\bibinfo{volume}{892}}, \bibinfo{pages}{L21} (\bibinfo{year}{2020}).

\bibitem{Bellotti2026}
\bibinfo{author}{{Bellotti}, S.} \emph{et~al.}
\newblock \bibinfo{title}{{Spectropolarimetric characterisation of exoplanet host stars in preparation of the Ariel mission: II. The magnetised wind environment of TOI-1860, DS Tuc A, and HD 63433}}.
\newblock \emph{\bibinfo{journal}{Astron.\ Astrophys.}} \textbf{\bibinfo{volume}{705}}, \bibinfo{pages}{A40} (\bibinfo{year}{2026}).

\bibitem{Vidotto2020}
\bibinfo{author}{{Vidotto}, A.~A.} \& \bibinfo{author}{{Cleary}, A.}
\newblock \bibinfo{title}{{Stellar wind effects on the atmospheres of close-in giants: a possible reduction in escape instead of increased erosion}}.
\newblock \emph{\bibinfo{journal}{Mon.\ Not.\ R.\ Astron.\ Soc.}} \textbf{\bibinfo{volume}{494}}, \bibinfo{pages}{2417--2428} (\bibinfo{year}{2020}).

\bibitem{SForcada2019}
\bibinfo{author}{{Sanz-Forcada}, J.}, \bibinfo{author}{{Stelzer}, B.}, \bibinfo{author}{{Coffaro}, M.}, \bibinfo{author}{{Raetz}, S.} \& \bibinfo{author}{{Alvarado-G{\'o}mez}, J.~D.}
\newblock \bibinfo{title}{{Multi-wavelength variability of the young solar analog {\ensuremath{\i}} Horologii. X-ray cycle, star spots, flares, and UV emission}}.
\newblock \emph{\bibinfo{journal}{Astron.\ Astrophys.}} \textbf{\bibinfo{volume}{631}}, \bibinfo{pages}{A45} (\bibinfo{year}{2019}).

\bibitem{Skumanich1972}
\bibinfo{author}{{Skumanich}, A.}
\newblock \bibinfo{title}{{Time Scales for Ca II Emission Decay, Rotational Braking, and Lithium Depletion}}.
\newblock \emph{\bibinfo{journal}{Astrophys.\ J.}} \textbf{\bibinfo{volume}{171}}, \bibinfo{pages}{565} (\bibinfo{year}{1972}).

\bibitem{France2025}
\bibinfo{author}{{France}, K.} \emph{et~al.}
\newblock \bibinfo{title}{{A Semiempirical Estimate of Solar Extreme-ultraviolet Evolution from 10 Myr to 10 Gyr}}.
\newblock \emph{\bibinfo{journal}{Astron.\ J.}} \textbf{\bibinfo{volume}{170}}, \bibinfo{pages}{159} (\bibinfo{year}{2025}).

\bibitem{Caldiroli2021}
\bibinfo{author}{{Caldiroli}, A.} \emph{et~al.}
\newblock \bibinfo{title}{{Irradiation-driven escape of primordial planetary atmospheres. I. The ATES photoionization hydrodynamics code}}.
\newblock \emph{\bibinfo{journal}{Astron.\ Astrophys.}} \textbf{\bibinfo{volume}{655}}, \bibinfo{pages}{A30} (\bibinfo{year}{2021}).

\bibitem{Lampon2021}
\bibinfo{author}{{Lamp{\'o}n}, M.} \emph{et~al.}
\newblock \bibinfo{title}{{Evidence of energy-, recombination-, and photon-limited escape regimes in giant planet H/He atmospheres}}.
\newblock \emph{\bibinfo{journal}{Astron.\ Astrophys.}} \textbf{\bibinfo{volume}{648}}, \bibinfo{pages}{L7} (\bibinfo{year}{2021}).

\bibitem{Lampon2023}
\bibinfo{author}{{Lamp{\'o}n}, M.} \emph{et~al.}
\newblock \bibinfo{title}{{Characterisation of the upper atmospheres of HAT-P-32 b, WASP-69 b, GJ 1214 b, and WASP-76 b through their He I triplet absorption}}.
\newblock \emph{\bibinfo{journal}{Astron.\ Astrophys.}} \textbf{\bibinfo{volume}{673}}, \bibinfo{pages}{A140} (\bibinfo{year}{2023}).

\bibitem{Wang2021}
\bibinfo{author}{{Wang}, L.} \& \bibinfo{author}{{Dai}, F.}
\newblock \bibinfo{title}{{Metastable Helium Absorptions with 3D Hydrodynamics and Self-consistent Photochemistry. II. WASP-107b, Stellar Wind, Radiation Pressure, and Shear Instability}}.
\newblock \emph{\bibinfo{journal}{Astrophys.\ J.}} \textbf{\bibinfo{volume}{914}}, \bibinfo{pages}{99} (\bibinfo{year}{2021}).

\bibitem{MacLeod2022}
\bibinfo{author}{{MacLeod}, M.} \& \bibinfo{author}{{Oklop{\v{c}}i{\'c}}, A.}
\newblock \bibinfo{title}{{Stellar Wind Confinement of Evaporating Exoplanet Atmospheres and Its Signatures in 1083 nm Observations}}.
\newblock \emph{\bibinfo{journal}{Astrophys.\ J.}} \textbf{\bibinfo{volume}{926}}, \bibinfo{pages}{226} (\bibinfo{year}{2022}).

\bibitem{Owen2012}
\bibinfo{author}{{Owen}, J.~E.} \& \bibinfo{author}{{Jackson}, A.~P.}
\newblock \bibinfo{title}{{Planetary evaporation by UV \& X-ray radiation: basic hydrodynamics}}.
\newblock \emph{\bibinfo{journal}{Mon.\ Not.\ R.\ Astron.\ Soc.}} \textbf{\bibinfo{volume}{425}}, \bibinfo{pages}{2931--2947} (\bibinfo{year}{2012}).

\bibitem{Lopez2017}
\bibinfo{author}{{Lopez}, E.~D.}
\newblock \bibinfo{title}{{Born dry in the photoevaporation desert: Kepler's ultra-short-period planets formed water-poor}}.
\newblock \emph{\bibinfo{journal}{Mon.\ Not.\ R.\ Astron.\ Soc.}} \textbf{\bibinfo{volume}{472}}, \bibinfo{pages}{245--253} (\bibinfo{year}{2017}).

\bibitem{Owen2018}
\bibinfo{author}{{Owen}, J.~E.} \& \bibinfo{author}{{Murray-Clay}, R.}
\newblock \bibinfo{title}{{Metallicity-dependent signatures in the Kepler planets}}.
\newblock \emph{\bibinfo{journal}{Mon.\ Not.\ R.\ Astron.\ Soc.}} \textbf{\bibinfo{volume}{480}}, \bibinfo{pages}{2206--2216} (\bibinfo{year}{2018}).

\bibitem{Bourrier2015}
\bibinfo{author}{{Bourrier}, V.}, \bibinfo{author}{{Ehrenreich}, D.} \& \bibinfo{author}{{Lecavelier des Etangs}, A.}
\newblock \bibinfo{title}{{Radiative braking in the extended exosphere of GJ 436 b}}.
\newblock \emph{\bibinfo{journal}{Astron.\ Astrophys.}} \textbf{\bibinfo{volume}{582}}, \bibinfo{pages}{A65} (\bibinfo{year}{2015}).

\bibitem{Allart2018}
\bibinfo{author}{{Allart}, R.} \emph{et~al.}
\newblock \bibinfo{title}{{Spectrally resolved helium absorption from the extended atmosphere of a warm Neptune-mass exoplanet}}.
\newblock \emph{\bibinfo{journal}{Science}} \textbf{\bibinfo{volume}{362}}, \bibinfo{pages}{1384--1387} (\bibinfo{year}{2018}).

\bibitem{DSantos2023}
\bibinfo{author}{{Dos Santos}, L.~A.}, \bibinfo{author}{{Alam}, M.~K.}, \bibinfo{author}{{Espinoza}, N.} \& \bibinfo{author}{{Vissapragada}, S.}
\newblock \bibinfo{title}{{Observing Atmospheric Escape in Sub-Jovian Worlds with JWST}}.
\newblock \emph{\bibinfo{journal}{Astron.\ J.}} \textbf{\bibinfo{volume}{165}}, \bibinfo{pages}{244} (\bibinfo{year}{2023}).

\bibitem{Vidal2004}
\bibinfo{author}{{Vidal-Madjar}, A.} \emph{et~al.}
\newblock \bibinfo{title}{{Detection of Oxygen and Carbon in the Hydrodynamically Escaping Atmosphere of the Extrasolar Planet HD 209458b}}.
\newblock \emph{\bibinfo{journal}{Astrophys.\ J.l}} \textbf{\bibinfo{volume}{604}}, \bibinfo{pages}{L69--L72} (\bibinfo{year}{2004}).

\bibitem{Sing19}
\bibinfo{author}{{Sing}, D.~K.} \emph{et~al.}
\newblock \bibinfo{title}{{The Hubble Space Telescope PanCET Program: Exospheric Mg II and Fe II in the Near-ultraviolet Transmission Spectrum of WASP-121b Using Jitter Decorrelation}}.
\newblock \emph{\bibinfo{journal}{Astron.\ J.}} \textbf{\bibinfo{volume}{158}}, \bibinfo{pages}{91} (\bibinfo{year}{2019}).

\bibitem{Allart2025}
\bibinfo{author}{{Allart}, R.} \emph{et~al.}
\newblock \bibinfo{title}{{A complex structure of escaping helium spanning more than half the orbit of the ultra-hot Jupiter WASP-121 b}}.
\newblock \emph{\bibinfo{journal}{Nature Communications}} \textbf{\bibinfo{volume}{16}}, \bibinfo{pages}{10822} (\bibinfo{year}{2025}).

\bibitem{Namekata2026}
\bibinfo{author}{{Namekata}, K.} \emph{et~al.}
\newblock \bibinfo{title}{{Discovery of multi-temperature coronal mass ejection signatures from a young solar analogue}}.
\newblock \emph{\bibinfo{journal}{Nature Astronomy}} \textbf{\bibinfo{volume}{10}}, \bibinfo{pages}{64--75} (\bibinfo{year}{2026}).

\bibitem{FMackey2019}
\bibinfo{author}{{Foreman-Mackey}, D.} \emph{et~al.}
\newblock \bibinfo{title}{{emcee v3: A Python ensemble sampling toolkit for affine-invariant MCMC}}.
\newblock \emph{\bibinfo{journal}{The Journal of Open Source Software}} \textbf{\bibinfo{volume}{4}}, \bibinfo{pages}{1864} (\bibinfo{year}{2019}).

\bibitem{Zhang2023}
\bibinfo{author}{{Zhang}, Z.} \emph{et~al.}
\newblock \bibinfo{title}{{Giant tidal tails of helium escaping the hot Jupiter HAT-P-32 b}}.
\newblock \emph{\bibinfo{journal}{Science Advances}} \textbf{\bibinfo{volume}{9}}, \bibinfo{pages}{eadf8736} (\bibinfo{year}{2023}).

\bibitem{Lecavelier2010}
\bibinfo{author}{{Lecavelier Des Etangs}, A.} \emph{et~al.}
\newblock \bibinfo{title}{{Evaporation of the planet HD 189733b observed in H I Lyman-{\ensuremath{\alpha}}}}.
\newblock \emph{\bibinfo{journal}{Astron.\ Astrophys.}} \textbf{\bibinfo{volume}{514}}, \bibinfo{pages}{A72} (\bibinfo{year}{2010}).

\bibitem{BJaffel2022}
\bibinfo{author}{{Ben-Jaffel}, L.} \emph{et~al.}
\newblock \bibinfo{title}{{Signatures of strong magnetization and a metal-poor atmosphere for a Neptune-sized exoplanet}}.
\newblock \emph{\bibinfo{journal}{Nature Astronomy}} \textbf{\bibinfo{volume}{6}}, \bibinfo{pages}{141--153} (\bibinfo{year}{2022}).

\bibitem{Zhang2022}
\bibinfo{author}{{Zhang}, M.} \emph{et~al.}
\newblock \bibinfo{title}{{Detection of Ongoing Mass Loss from HD 63433c, a Young Mini-Neptune}}.
\newblock \emph{\bibinfo{journal}{Astron.\ J.}} \textbf{\bibinfo{volume}{163}}, \bibinfo{pages}{68} (\bibinfo{year}{2022}).

\bibitem{BJaffel2013}
\bibinfo{author}{{Ben-Jaffel}, L.} \& \bibinfo{author}{{Ballester}, G.~E.}
\newblock \bibinfo{title}{{Hubble Space Telescope detection of oxygen in the atmosphere of exoplanet HD 189733b}}.
\newblock \emph{\bibinfo{journal}{Astron.\ Astrophys.}} \textbf{\bibinfo{volume}{553}}, \bibinfo{pages}{A52} (\bibinfo{year}{2013}).

\bibitem{Loyd2014}
\bibinfo{author}{{Loyd}, R.~O.~P.} \& \bibinfo{author}{{France}, K.}
\newblock \bibinfo{title}{{Fluctuations and Flares in the Ultraviolet Line Emission of Cool Stars: Implications for Exoplanet Transit Observations}}.
\newblock \emph{\bibinfo{journal}{Astrophys.\ J.s}} \textbf{\bibinfo{volume}{211}}, \bibinfo{pages}{9} (\bibinfo{year}{2014}).

\bibitem{Pineda2021}
\bibinfo{author}{{Pineda}, J.~S.}, \bibinfo{author}{{Youngblood}, A.} \& \bibinfo{author}{{France}, K.}
\newblock \bibinfo{title}{{The Far Ultraviolet M-dwarf Evolution Survey. I. The Rotational Evolution of High-energy Emissions}}.
\newblock \emph{\bibinfo{journal}{Astrophys.\ J.}} \textbf{\bibinfo{volume}{911}}, \bibinfo{pages}{111} (\bibinfo{year}{2021}).

\bibitem{Loyd2023}
\bibinfo{author}{{Loyd}, R.~O.~P.} \emph{et~al.}
\newblock \bibinfo{title}{{Flares, Rotation, Activity Cycles, and a Magnetic Star-Planet Interaction Hypothesis for the Far-ultraviolet Emission of GJ 436}}.
\newblock \emph{\bibinfo{journal}{Astron.\ J.}} \textbf{\bibinfo{volume}{165}}, \bibinfo{pages}{146} (\bibinfo{year}{2023}).

\bibitem{Romanova2018}
\bibinfo{author}{{Romanova}, M.~M.}, \bibinfo{author}{{Blinova}, A.~A.}, \bibinfo{author}{{Ustyugova}, G.~V.}, \bibinfo{author}{{Koldoba}, A.~V.} \& \bibinfo{author}{{Lovelace}, R.~V.~E.}
\newblock \bibinfo{title}{{Properties of strong and weak propellers from MHD simulations}}.
\newblock \emph{\bibinfo{journal}{\na}} \textbf{\bibinfo{volume}{62}}, \bibinfo{pages}{94--114} (\bibinfo{year}{2018}).

\bibitem{Romanova2015}
\bibinfo{author}{{Romanova}, M.~M.} \& \bibinfo{author}{{Owocki}, S.~P.}
\newblock \bibinfo{title}{{Accretion, Outflows, and Winds of Magnetized Stars}}.
\newblock \emph{\bibinfo{journal}{\ssr}} \textbf{\bibinfo{volume}{191}}, \bibinfo{pages}{339--389} (\bibinfo{year}{2015}).


\bibitem{SForcada2011}
\bibinfo{author}{{Sanz-Forcada}, J.} \emph{et~al.}
\newblock \bibinfo{title}{{Estimation of the XUV radiation onto close planets and their evaporation}}.
\newblock \emph{\bibinfo{journal}{Astron.\ Astrophys.}} \textbf{\bibinfo{volume}{532}}, \bibinfo{pages}{A6} (\bibinfo{year}{2011}).

\bibitem{Vidotto2014}
\bibinfo{author}{{Vidotto}, A.~A.} \emph{et~al.}
\newblock \bibinfo{title}{{Stellar magnetism: empirical trends with age and rotation}}.
\newblock \emph{\bibinfo{journal}{Mon.\ Not.\ R.\ Astron.\ Soc.}} \textbf{\bibinfo{volume}{441}}, \bibinfo{pages}{2361--2374} (\bibinfo{year}{2014}).

\bibitem{Mariska1992}
\bibinfo{author}{Mariska, J.~T.}
\newblock \emph{\bibinfo{title}{The Solar Transition Region}} Vol.~\bibinfo{volume}{23} of \emph{\bibinfo{series}{Cambridge Astrophysics}} (\bibinfo{publisher}{Cambridge University Press}, \bibinfo{year}{1992}).

\bibitem{Warren1998}
\bibinfo{author}{{Warren}, H.~P.}, \bibinfo{author}{{Mariska}, J.~T.} \& \bibinfo{author}{{Lean}, J.}
\newblock \bibinfo{title}{{A new reference spectrum for the EUV irradiance of the quiet Sun 2. Comparisons with observations and previous models}}.
\newblock \emph{\bibinfo{journal}{\jgr}} \textbf{\bibinfo{volume}{103}}, \bibinfo{pages}{12091--12102} (\bibinfo{year}{1998}).

\bibitem{Duvvuri2021}
\bibinfo{author}{{Duvvuri}, G.~M.} \emph{et~al.}
\newblock \bibinfo{title}{{Reconstructing the Extreme Ultraviolet Emission of Cool Dwarfs Using Differential Emission Measure Polynomials}}.
\newblock \emph{\bibinfo{journal}{Astrophys.\ J.}} \textbf{\bibinfo{volume}{913}}, \bibinfo{pages}{40} (\bibinfo{year}{2021}).

\bibitem{Feinstein2022}
\bibinfo{author}{{Feinstein}, A.~D.} \emph{et~al.}
\newblock \bibinfo{title}{{AU Microscopii in the Far-UV: Observations in Quiescence, during Flares, and Implications for AU Mic b and c}}.
\newblock \emph{\bibinfo{journal}{Astron.\ J.}} \textbf{\bibinfo{volume}{164}}, \bibinfo{pages}{110} (\bibinfo{year}{2022}).

\bibitem{Duvvuri2023}
\bibinfo{author}{{Duvvuri}, G.~M.} \emph{et~al.}
\newblock \bibinfo{title}{{The High-energy Spectrum of the Young Planet Host V1298 Tau}}.
\newblock \emph{\bibinfo{journal}{Astron.\ J.}} \textbf{\bibinfo{volume}{166}}, \bibinfo{pages}{196} (\bibinfo{year}{2023}).

\bibitem{Dere1997}
\bibinfo{author}{{Dere}, K.~P.}, \bibinfo{author}{{Landi}, E.}, \bibinfo{author}{{Mason}, H.~E.}, \bibinfo{author}{{Monsignori Fossi}, B.~C.} \& \bibinfo{author}{{Young}, P.~R.}
\newblock \bibinfo{title}{{CHIANTI - an atomic database for emission lines}}.
\newblock \emph{\bibinfo{journal}{Astron.\ Astrophys.s}} \textbf{\bibinfo{volume}{125}}, \bibinfo{pages}{149--173} (\bibinfo{year}{1997}).

\bibitem{DelZanna2021}
\bibinfo{author}{{Del Zanna}, G.}, \bibinfo{author}{{Dere}, K.~P.}, \bibinfo{author}{{Young}, P.~R.} \& \bibinfo{author}{{Landi}, E.}
\newblock \bibinfo{title}{{CHIANTI{\textemdash}An Atomic Database for Emission Lines. XVI. Version 10, Further Extensions}}.
\newblock \emph{\bibinfo{journal}{Astrophys.\ J.}} \textbf{\bibinfo{volume}{909}}, \bibinfo{pages}{38} (\bibinfo{year}{2021}).

\bibitem{France2013}
\bibinfo{author}{{France}, K.} \emph{et~al.}
\newblock \bibinfo{title}{{The Ultraviolet Radiation Environment around M dwarf Exoplanet Host Stars}}.
\newblock \emph{\bibinfo{journal}{Astrophys.\ J.}} \textbf{\bibinfo{volume}{763}}, \bibinfo{pages}{149} (\bibinfo{year}{2013}).

\bibitem{Youngblood2021}
\bibinfo{author}{{Youngblood}, A.}, \bibinfo{author}{{Pineda}, J.~S.} \& \bibinfo{author}{{France}, K.}
\newblock \bibinfo{title}{{FUMES. II. Ly{\ensuremath{\alpha}} Reconstructions of Young, Active M Dwarfs}}.
\newblock \emph{\bibinfo{journal}{Astrophys.\ J.}} \textbf{\bibinfo{volume}{911}}, \bibinfo{pages}{112} (\bibinfo{year}{2021}).



\bibitem{Youngblood2022}
\bibinfo{author}{{Youngblood}, A.} \emph{et~al.}
\newblock \bibinfo{title}{{Intrinsic Ly{\ensuremath{\alpha}} Profiles of High-velocity G, K, and M Dwarfs}}.
\newblock \emph{\bibinfo{journal}{Astrophys.\ J.}} \textbf{\bibinfo{volume}{926}}, \bibinfo{pages}{129} (\bibinfo{year}{2022}).

\bibitem{Zuniga2021}
\bibinfo{author}{{Z{\'u}{\~n}iga-Fern{\'a}ndez}, S.} \emph{et~al.}
\newblock \bibinfo{title}{{Search for associations containing young stars (SACY). VIII. An updated census of spectroscopic binary systems exhibiting hints of non-universal multiplicity among their associations}}.
\newblock \emph{\bibinfo{journal}{Astron.\ Astrophys.}} \textbf{\bibinfo{volume}{645}}, \bibinfo{pages}{A30} (\bibinfo{year}{2021}).

\bibitem{Wood2004}
\bibinfo{author}{{Wood}, B.~E.} \emph{et~al.}
\newblock \bibinfo{title}{{Two New Low Galactic D/H Measurements from the Far Ultraviolet Spectroscopic Explorer}}.
\newblock \emph{\bibinfo{journal}{Astrophys.\ J.}} \textbf{\bibinfo{volume}{609}}, \bibinfo{pages}{838--853} (\bibinfo{year}{2004}).

\bibitem{Hebrard2003}
\bibinfo{author}{{H{\'e}brard}, G.} \& \bibinfo{author}{{Moos}, H.~W.}
\newblock \bibinfo{title}{{The Deuterium-to-Oxygen Ratio in the Interstellar Medium}}.
\newblock \emph{\bibinfo{journal}{Astrophys.\ J.}} \textbf{\bibinfo{volume}{599}}, \bibinfo{pages}{297--311} (\bibinfo{year}{2003}).

\bibitem{Linsky2006}
\bibinfo{author}{{Linsky}, J.~L.} \emph{et~al.}
\newblock \bibinfo{title}{{What Is the Total Deuterium Abundance in the Local Galactic Disk?}}
\newblock \emph{\bibinfo{journal}{Astrophys.\ J.}} \textbf{\bibinfo{volume}{647}}, \bibinfo{pages}{1106--1124} (\bibinfo{year}{2006}).

\bibitem{Redfield2008}
\bibinfo{author}{{Redfield}, S.} \& \bibinfo{author}{{Linsky}, J.~L.}
\newblock \bibinfo{title}{{The Structure of the Local Interstellar Medium. IV. Dynamics, Morphology, Physical Properties, and Implications of Cloud-Cloud Interactions}}.
\newblock \emph{\bibinfo{journal}{Astrophys.\ J.}} \textbf{\bibinfo{volume}{673}}, \bibinfo{pages}{283--314} (\bibinfo{year}{2008}).

\bibitem{Loyd2018}
\bibinfo{author}{{Loyd}, R.~O.~P.} \emph{et~al.}
\newblock \bibinfo{title}{{The MUSCLES Treasury Survey. V. FUV Flares on Active and Inactive M Dwarfs}}.
\newblock \emph{\bibinfo{journal}{Astrophys.\ J.}} \textbf{\bibinfo{volume}{867}}, \bibinfo{pages}{71} (\bibinfo{year}{2018}).

\bibitem{Hawley1991}
\bibinfo{author}{{Hawley}, S.~L.} \& \bibinfo{author}{{Pettersen}, B.~R.}
\newblock \bibinfo{title}{{The Great Flare of 1985 April 12 on AD Leonis}}.
\newblock \emph{\bibinfo{journal}{Astrophys.\ J.}} \textbf{\bibinfo{volume}{378}}, \bibinfo{pages}{725} (\bibinfo{year}{1991}).

\bibitem{Loyd2018hazmat}
\bibinfo{author}{{Loyd}, R.~O.~P.} \emph{et~al.}
\newblock \bibinfo{title}{{HAZMAT. IV. Flares and Superflares on Young M Stars in the Far Ultraviolet}}.
\newblock \emph{\bibinfo{journal}{Astrophys.\ J.}} \textbf{\bibinfo{volume}{867}}, \bibinfo{pages}{70} (\bibinfo{year}{2018}).

\bibitem{Froning2019}
\bibinfo{author}{{Froning}, C.~S.} \emph{et~al.}
\newblock \bibinfo{title}{{A Hot Ultraviolet Flare on the M Dwarf Star GJ 674}}.
\newblock \emph{\bibinfo{journal}{Astrophys.\ J.l}} \textbf{\bibinfo{volume}{871}}, \bibinfo{pages}{L26} (\bibinfo{year}{2019}).

\bibitem{Bourrier2021}
\bibinfo{author}{{Bourrier}, V.} \emph{et~al.}
\newblock \bibinfo{title}{{The Hubble PanCET program: long-term chromospheric evolution and flaring activity of the M dwarf host GJ 3470}}.
\newblock \emph{\bibinfo{journal}{Astron.\ Astrophys.}} \textbf{\bibinfo{volume}{650}}, \bibinfo{pages}{A73} (\bibinfo{year}{2021}).

\bibitem{Macgregor2021}
\bibinfo{author}{{MacGregor}, M.~A.} \emph{et~al.}
\newblock \bibinfo{title}{{Discovery of an Extremely Short Duration Flare from Proxima Centauri Using Millimeter through Far-ultraviolet Observations}}.
\newblock \emph{\bibinfo{journal}{Astrophys.\ J.l}} \textbf{\bibinfo{volume}{911}}, \bibinfo{pages}{L25} (\bibinfo{year}{2021}).

\bibitem{Hazra2022}
\bibinfo{author}{{Hazra}, G.}, \bibinfo{author}{{Vidotto}, A.~A.}, \bibinfo{author}{{Carolan}, S.}, \bibinfo{author}{{Villarreal D'Angelo}, C.} \& \bibinfo{author}{{Manchester}, W.}
\newblock \bibinfo{title}{{The impact of coronal mass ejections and flares on the atmosphere of the hot Jupiter HD189733b}}.
\newblock \emph{\bibinfo{journal}{Mon.\ Not.\ R.\ Astron.\ Soc.}} \textbf{\bibinfo{volume}{509}}, \bibinfo{pages}{5858--5871} (\bibinfo{year}{2022}).

\bibitem{Pillitteri2022}
\bibinfo{author}{{Pillitteri}, I.} \emph{et~al.}
\newblock \bibinfo{title}{{X-ray flares of the young planet host Ds Tucanae A}}.
\newblock \emph{\bibinfo{journal}{Astron.\ Astrophys.}} \textbf{\bibinfo{volume}{666}}, \bibinfo{pages}{A198} (\bibinfo{year}{2022}).

\bibitem{AGomez2018}
\bibinfo{author}{{Alvarado-G{\'o}mez}, J.~D.}, \bibinfo{author}{{Drake}, J.~J.}, \bibinfo{author}{{Cohen}, O.}, \bibinfo{author}{{Moschou}, S.~P.} \& \bibinfo{author}{{Garraffo}, C.}
\newblock \bibinfo{title}{{Suppression of Coronal Mass Ejections in Active Stars by an Overlying Large-scale Magnetic Field: A Numerical Study}}.
\newblock \emph{\bibinfo{journal}{Astrophys.\ J.}} \textbf{\bibinfo{volume}{862}}, \bibinfo{pages}{93} (\bibinfo{year}{2018}).

\bibitem{Lanza2012}
\bibinfo{author}{{Lanza}, A.~F.}
\newblock \bibinfo{title}{{Star-planet magnetic interaction and activity in late-type stars with close-in planets}}.
\newblock \emph{\bibinfo{journal}{Astron.\ Astrophys.}} \textbf{\bibinfo{volume}{544}}, \bibinfo{pages}{A23} (\bibinfo{year}{2012}).

\bibitem{Woods2005}
\bibinfo{author}{{Woods}, T.~N.} \emph{et~al.}
\newblock \bibinfo{title}{{Solar EUV Experiment (SEE): Mission overview and first results}}.
\newblock \emph{\bibinfo{journal}{Journal of Geophysical Research (Space Physics)}} \textbf{\bibinfo{volume}{110}}, \bibinfo{pages}{A01312} (\bibinfo{year}{2005}).

\bibitem{Program_DOI}
\bibinfo{author}{{Dos Santos}, L. A.}
\newblock \bibinfo{title}{{HST/FUV time-series of DS Tuc A}}.
\newblock \emph{\bibinfo{publisher}{Mikulski Archive for Space Telescopes (MAST)}}. \urlprefix\url{https://doi.org/10.17909/w2ca-y646} (\bibinfo{year}{2026}).

\bibitem{dos_santos_2026_22778164}
\bibinfo{author}{{Dos Santos}, L. A.}
\newblock \bibinfo{title}{{HST/STIS/FUV transits of DS Tuc Ab in programs GO-16085 and GO-16723}}.
\newblock \emph{\bibinfo{publisher}{Zenodo}}. \urlprefix\url{https://doi.org/10.5281/zenodo.22778164} (\bibinfo{year}{2026}).

\bibitem{Chamberlin2009}
\bibinfo{author}{{Chamberlin}, P.~C.} \emph{et~al.}
\newblock \bibinfo{title}{{Solar cycle minimum measurements of the solar extreme ultraviolet spectral irradiance on 14 April 2008}}.
\newblock \emph{\bibinfo{journal}{\grl}} \textbf{\bibinfo{volume}{36}}, \bibinfo{pages}{L05102} (\bibinfo{year}{2009}).

\bibitem{Rottman2005}
\bibinfo{author}{{Rottman}, G.}
\newblock \bibinfo{title}{{The SORCE Mission}}.
\newblock \emph{\bibinfo{journal}{\solphys}} \textbf{\bibinfo{volume}{230}}, \bibinfo{pages}{7--25} (\bibinfo{year}{2005}).

\bibitem{LISIRD}
\bibinfo{author}{{Laboratory for Atmospheric and Space Physics}.}
\newblock \bibinfo{title}{{LASP Interactive Solar Irradiance Datacenter}}.
\newblock \emph{\bibinfo{publisher}{Laboratory for Atmospheric and Space Physics}}. \urlprefix\url{https://doi.org/10.25980/L27Z-XD34} (\bibinfo{year}{2005}).

\bibitem{harris2020array}
\bibinfo{author}{Harris, C.~R.} \emph{et~al.}
\newblock \bibinfo{title}{Array programming with {NumPy}}.
\newblock \emph{\bibinfo{journal}{Nature}} \textbf{\bibinfo{volume}{585}}, \bibinfo{pages}{357--362} (\bibinfo{year}{2020}).
\newblock \urlprefix\url{https://doi.org/10.1038/s41586-020-2649-2}.

\bibitem{2020SciPy-NMeth}
\bibinfo{author}{Virtanen, P.} \emph{et~al.}
\newblock \bibinfo{title}{{{SciPy} 1.0: Fundamental Algorithms for Scientific Computing in Python}}.
\newblock \emph{\bibinfo{journal}{Nature Methods}} \textbf{\bibinfo{volume}{17}}, \bibinfo{pages}{261--272} (\bibinfo{year}{2020}).

\bibitem{Astropy13}
\bibinfo{author}{{Astropy Collaboration}} \emph{et~al.}
\newblock \bibinfo{title}{{Astropy: A community Python package for astronomy}}.
\newblock \emph{\bibinfo{journal}{Astron.\ Astrophys.}} \textbf{\bibinfo{volume}{558}}, \bibinfo{pages}{A33} (\bibinfo{year}{2013}).

\bibitem{Astropy18}
\bibinfo{author}{{Astropy Collaboration}} \emph{et~al.}
\newblock \bibinfo{title}{{The Astropy Project: Building an Open-science Project and Status of the v2.0 Core Package}}.
\newblock \emph{\bibinfo{journal}{Astron.\ J.}} \textbf{\bibinfo{volume}{156}}, \bibinfo{pages}{123} (\bibinfo{year}{2018}).

\bibitem{jupyter}
\bibinfo{author}{Kluyver, T.} \emph{et~al.}
\newblock \bibinfo{editor}{Loizides, F.} \& \bibinfo{editor}{Scmidt, B.} (eds) \emph{\bibinfo{title}{Jupyter notebooks - a publishing format for reproducible computational workflows}}.
\newblock (eds \bibinfo{editor}{Loizides, F.} \& \bibinfo{editor}{Scmidt, B.}) \emph{\bibinfo{booktitle}{Positioning and Power in Academic Publishing: Players, Agents and Agendas}}, \bibinfo{pages}{87--90} (\bibinfo{publisher}{IOS Press}, \bibinfo{address}{Netherlands}, \bibinfo{year}{2016}).
\newblock \urlprefix\url{https://eprints.soton.ac.uk/403913/}.

\bibitem{Hunter:2007}
\bibinfo{author}{Hunter, J.~D.}
\newblock \bibinfo{title}{Matplotlib: A 2d graphics environment}.
\newblock \emph{\bibinfo{journal}{Computing in Science \& Engineering}} \textbf{\bibinfo{volume}{9}}, \bibinfo{pages}{90--95} (\bibinfo{year}{2007}).

\end{thebibliography}

\clearpage


\section*{Supplementary material}

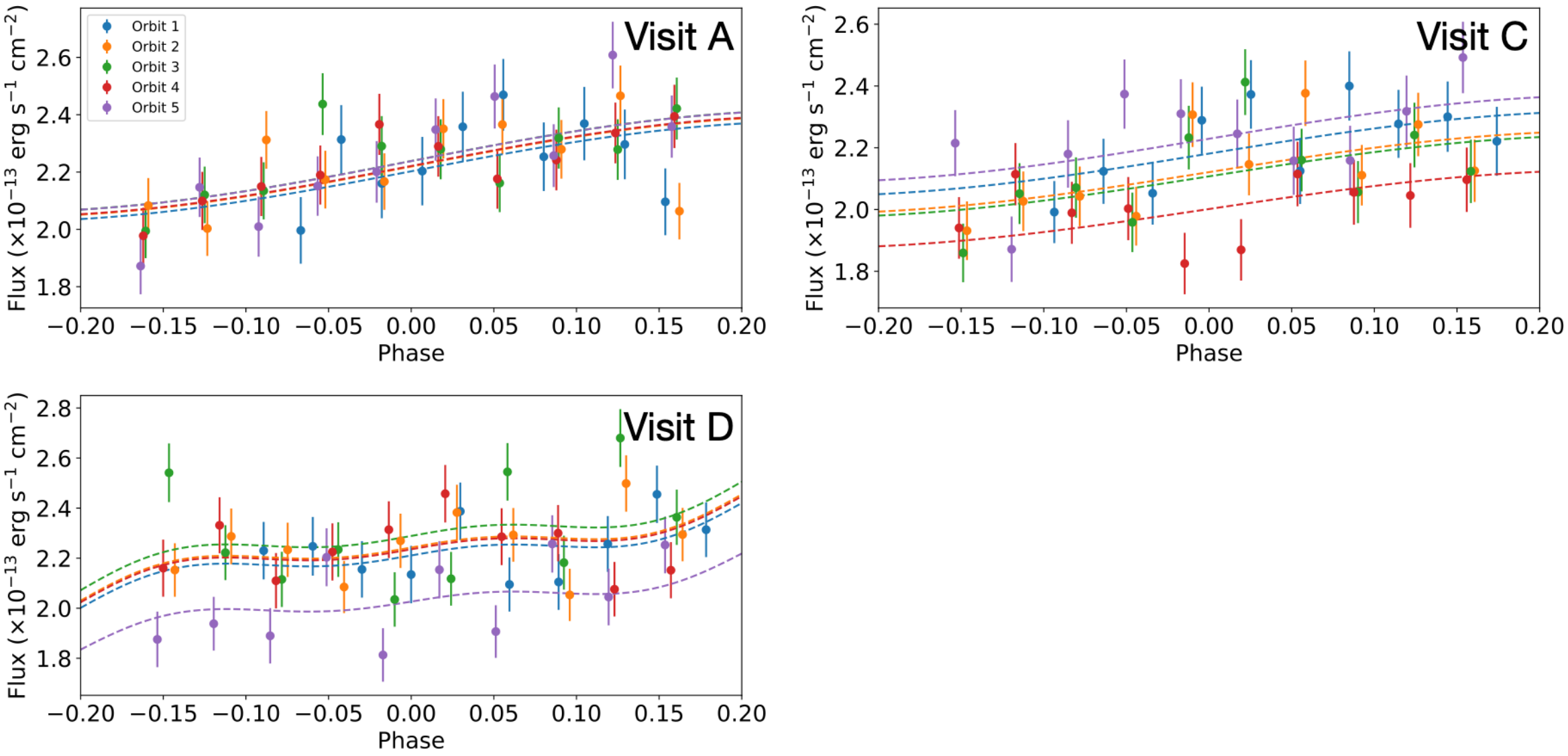


**Supplementary Figure 1. Broadband spectrophotometric light curves of DS Tuc A.** The fluxes were integrated between [1200, 1248] Å (excluding the Lyman-$\alpha$ line core, which has additional noise from the strong geocoronal background) phase-folded to the orbital period of *HST* in each of the transit visits. The observed trend is likely due to a combination of telescope breathing and slit losses; we fit this trend using the systematics model described in Methods 6.1 (dashed curves) and use the fitted systematic model to correct the transit light curves. Data are presented as mean flux values ± standard deviation.

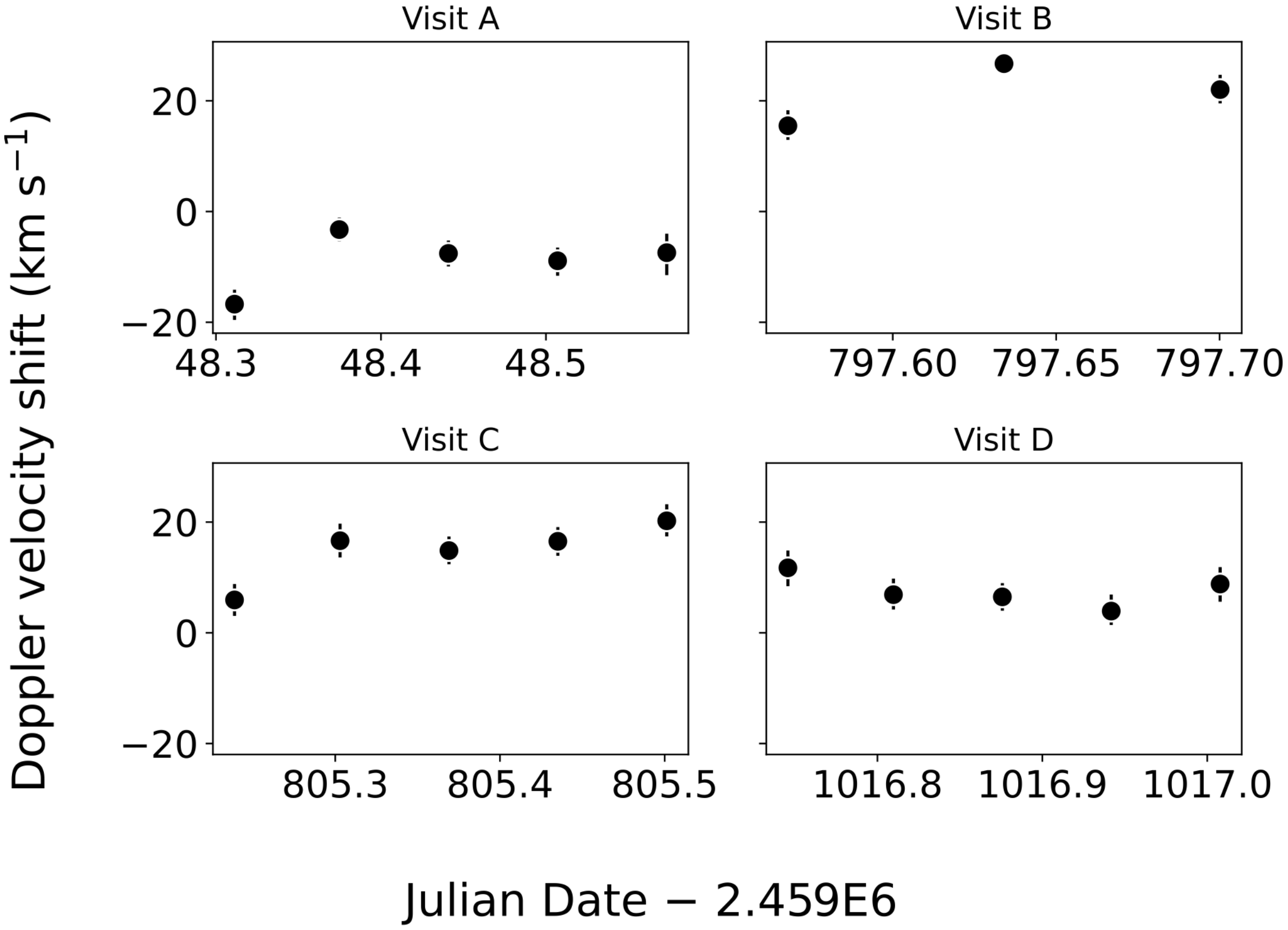


**Supplementary Figure 2. Systematic Doppler velocity shifts observed in our time series analysis.** These offsets are likely instrumental and were corrected for in the analysis reported on this manuscript. Data are presented as mean velocity values ± standard deviation.

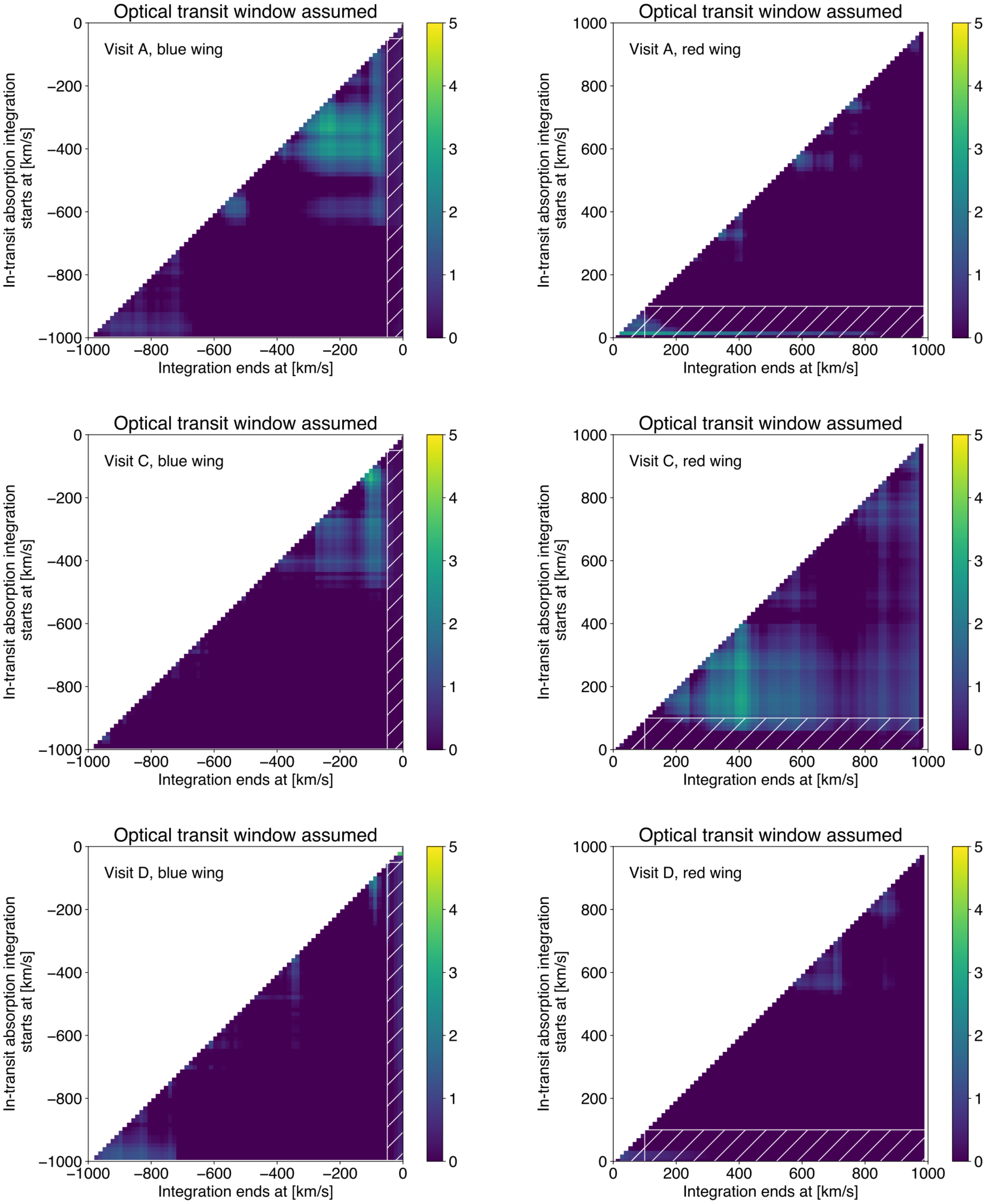


**Supplementary Figure 3. Optical-window Lyman-$\alpha$ absorption maps for the DS Tuc Ab transit visits in this study.** These maps were calculated assuming that in-transit and out-of-transit exposures follow the optical transit window. The y-axis represents the Doppler velocity where the flux integration begins and the x-axis is the velocity where integration ends. The hashed regions represent ranges with geocoronal contamination. The colormaps represent the signal-to-noise ratio of the absorption.

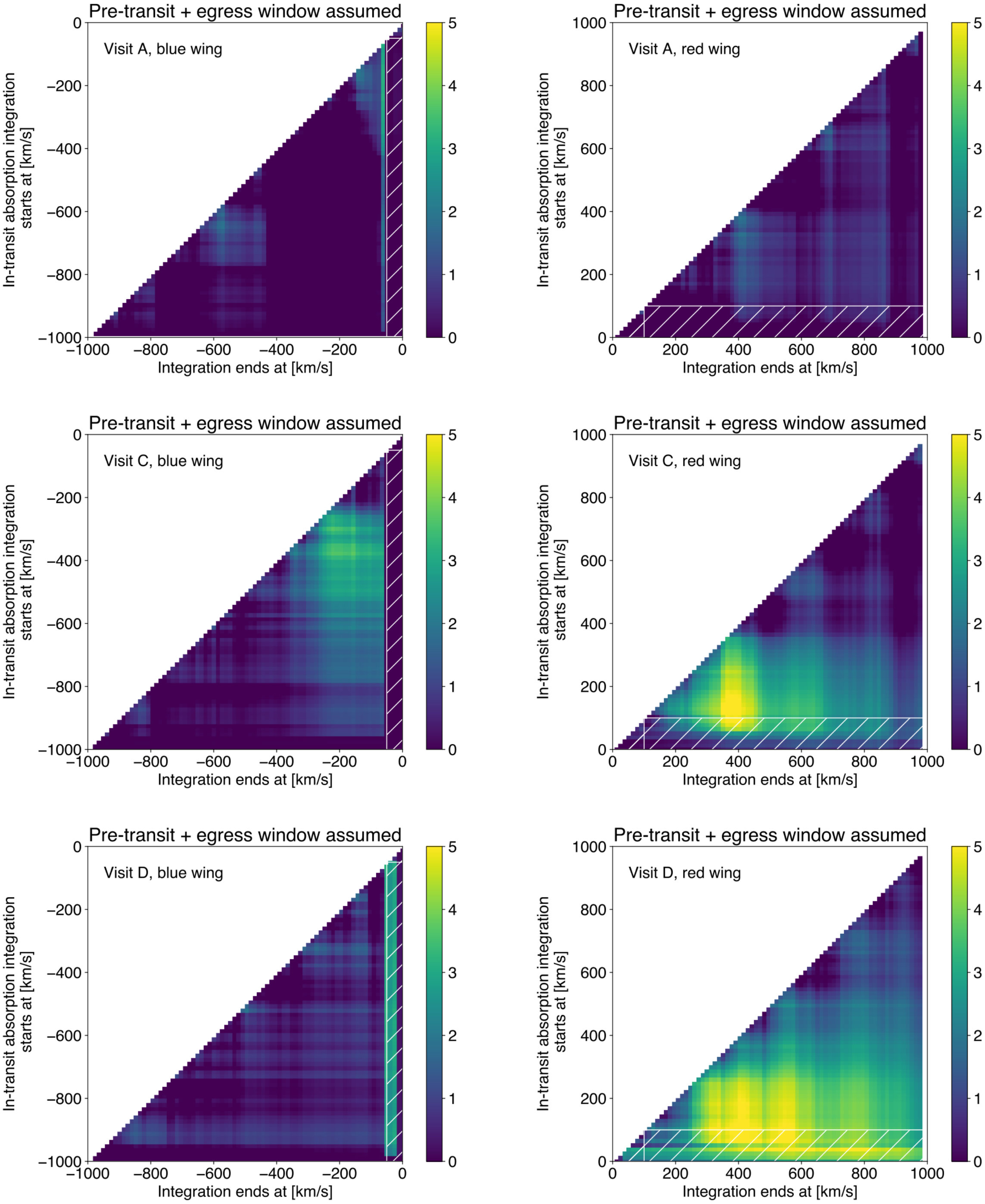


**Supplementary Figure 4. FUV-window Lyman-$\alpha$ absorption maps for the DS Tuc Ab transit visits in this study.** These maps were calculated assuming that the planetary absorption are in the pre-transit and egress phases. The y-axis represents the Doppler velocity where the flux integration begins and the x-axis is the velocity where integration ends. The hashed regions represent ranges with geocoronal contamination. The colormaps represent the signal-to-noise ratio of the absorption.

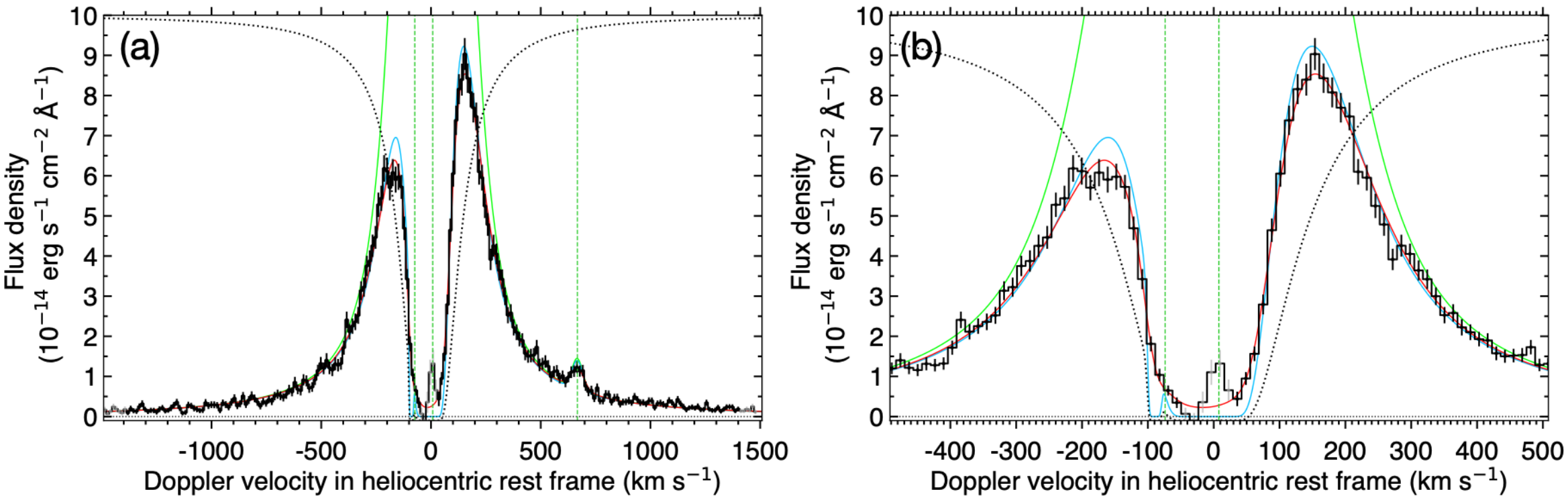


**Supplementary Figure 5. Lyman-$\alpha$ line profile of DS Tuc A.** (a) The black histograms show the observed spectrum, fit over points with black error bars. The green line is the best fit for the intrinsic stellar line profiles (Lyman-$\alpha$ and OV), at Earth distance. It yields the blue profile after ISM absorption, and the red profile after further convolution with the STIS LSF. Dashed green lines marks the deuterium, Lyman-$\alpha$, and OV transitions in the star rest frame. The total ISM absorption profile is plotted as a dotted black line (scaled to the plot vertical range). (b) Zoom in on the core of the stellar line. Data are presented as mean flux values ± standard deviation.

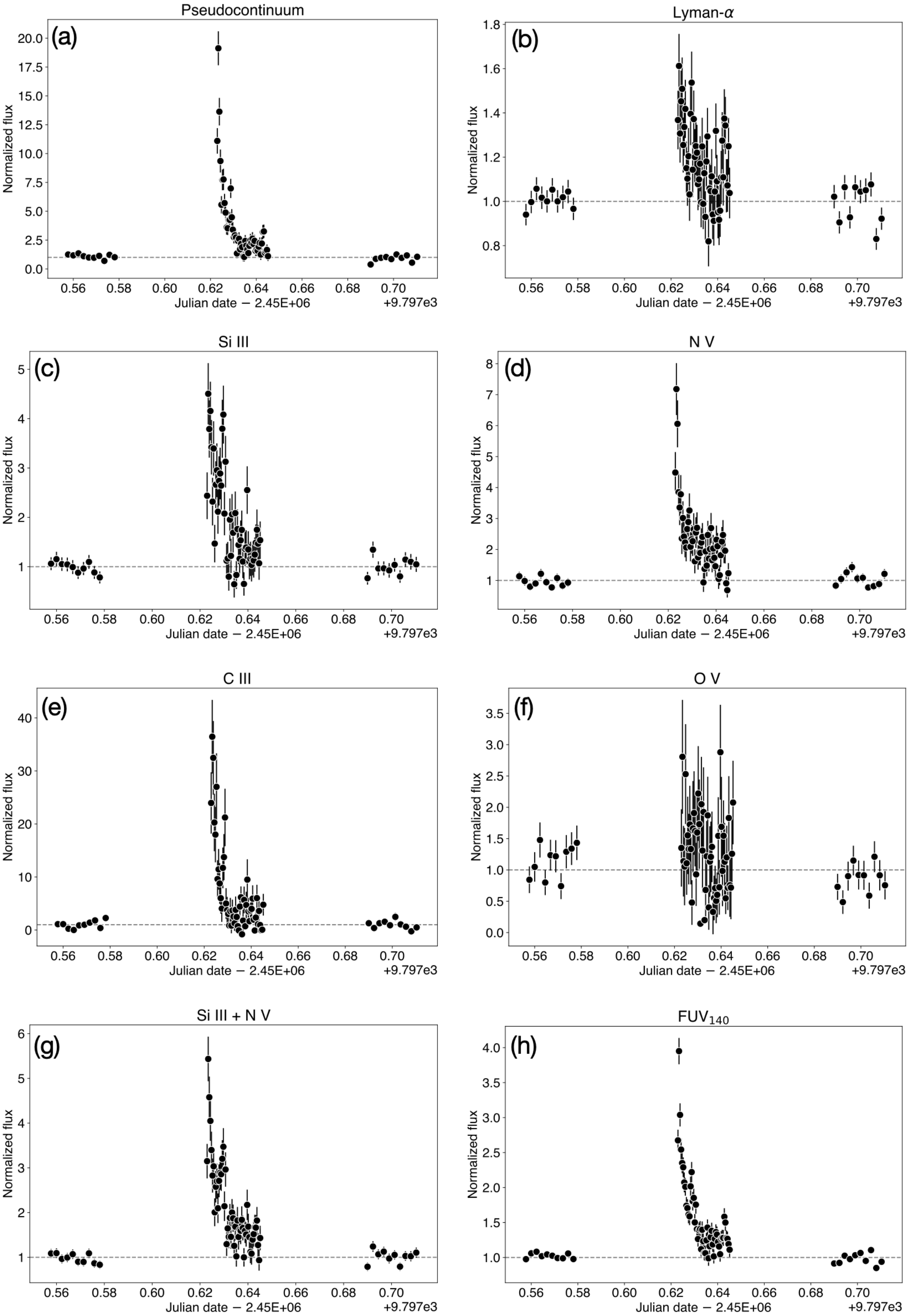


**Supplementary Figure 6. Flare light curves of DS Tuc A.** Each panel represents one of the spectral features (a)-(h) available in STIS/G140M spectra. Data are presented as mean flux values ± standard deviation.

**Supplementary Table 1.** Metrics of the FUV flare observed in DS Tuc A.

| Feature | Quiescent flux | Peak flux | Peak time | Peak ratio | Energy | Equivalent duration | FWHM |
|---|---|---|---|---|---|---|---|
| | **x $10^{-14}$ [erg/s/$cm^2$/Å]** | | **[s]** | | **[$10^{31}$ erg]** | **[s]** | **[s]** |
| Si III + N V | 4.64 ± 0.11 | 26.42 ± 3.87 | 5761.8 | 5.70 ± 0.85 | 2.24 ± 0.10 | 2078 ± 96 | 179 |
| All lines | 23.04 ± 0.27 | 91.47 ± 15.48 | 5765.9 | 3.97 ± 0.67 | 4.43 ± 0.20 | 828 ± 37 | 71 |
| S III | 0.30 ± 0.04 | 5.67 ± 1.88 | 5758.1 | 19.18 ± 6.85 | 0.39 ± 0.05 | 5691 ± 750 | 181 |
| Si III | 3.02 ± 0.10 | 13.45 ± 2.21 | 6299.3 | 4.46 ± 0.75 | 1.21 ± 0.09 | 1724 ± 126 | 359 |
| Lyman-α | 17.21 ± 0.23 | 42.30 ± 5.98 | 6257.5 | 2.46 ± 0.35 | 1.47 ± 0.16 | 367 ± 39 | 54 |
| O V | 0.78 ± 0.05 | 2.95 ± 0.93 | 6479.7 | 3.77 ± 1.21 | 0.06 ± 0.04 | 340 ± 212 | 56 |
| C III | 0.11 ± 0.02 | 3.90 ± 0.87 | 5758.1 | 36.29 ± 9.92 | 0.27 ± 0.02 | 10986 ± 993 | 199 |
| N V | 1.62 ± 0.05 | 12.86 ± 2.01 | 5785.7 | 7.94 ± 1.27 | 1.03 ± 0.05 | 2739 ± 145 | 136 |
| Pseudo-continuum | 2.15 ± 0.11 | 49.98 ± 8.58 | 5765.5 | 23.24 ± 4.16 | 2.20 ± 0.10 | 4401 ± 211 | 84 |



\end{document}